\documentclass{article}
\usepackage[T1]{fontenc}
\usepackage{fullpage,amsmath,amssymb,mathtools,amsthm}
\usepackage{enumitem}
\usepackage{microtype,booktabs,needspace}
\usepackage{algorithm,algpseudocode}
\usepackage{cite}

\usepackage{authblk}

\usepackage{etoolbox}
\patchcmd{\proof}{\pushQED{\qed}}{}{}{}
\patchcmd{\endproof}{\popQED}{}{}{}

\usepackage{xcolor}

\usepackage[hidelinks,hypertexnames=false,bookmarksdepth=2,bookmarksnumbered]{hyperref}
\usepackage{thmtools}
\usepackage[capitalise,noabbrev,nameinlink]{cleveref}

\usepackage[normalem]{ulem}

\newtheorem{theorem}{Theorem}[section]
\newtheorem{proposition}[theorem]{Proposition}
\newtheorem{lemma}[theorem]{Lemma}

\newtheorem{definition}[theorem]{Definition}

\newlist{props}{enumerate}{1}
\setlist[props]{label=(\roman*), ref=\thetheorem(\roman*)}

\crefname{propsi}{property}{properties}
\Crefname{propsi}{Property}{Properties}

\Crefname{theorem}{Theorem}{Theorems}
\Crefname{lemma}{Lemma}{Lemmas}
\Crefname{proposition}{Proposition}{Propositions}
\Crefname{corollary}{Corollary}{Corollaries}
\Crefname{definition}{Definition}{Definitions}
\Crefname{algorithm}{Algorithm}{Algorithms}
\Crefname{section}{Section}{Sections}
\Crefname{appendix}{Appendix}{Appendices}
\Crefname{table}{Table}{Tables}
\newcommand{\E}{\mathbb E}
\newcommand{\Prb}{\mathbb P}
\newcommand{\OPT}{\operatorname{OPT}}
\newcommand{\ALG}{\operatorname{ALG}}
\newcommand{\TSP}{\operatorname{TSP}}
\newcommand{\Repair}{\textsc{Repair}}
\newcommand{\WalkTree}{\textsc{WalkTree}}
\newcommand{\one}{\mathbf 1}
\newcommand{\eps}{\varepsilon}
\newcommand{\Unif}{\operatorname{Unif}}

\newcommand{\vis}{\operatorname{vis}}

\usepackage{bm}

\title{Single Sample Prophet Inequalities for\\the Prize-Collecting Traveling Salesman}

\author{Calum MacRury}
\author{Tsugunobu Miyake}
\author{Alejandro Toriello}
\affil{H. Milton Stewart School of Industrial and Systems Engineering, \\ Georgia Institute of Technology\\
  \small\texttt{calum.macrury@isye.gatech.edu, tmiyake3@gatech.edu, atoriello@isye.gatech.edu}}

\date{}

\begin{document}
\maketitle
\begin{abstract}
We study an online routing problem in which requests in a metric space are drawn independently from known distributions. Each time a request arrives, the algorithm must irrevocably accept or reject it, where a rejection incurs a location-dependent penalty. After all requests arrive, the algorithm plans a route serving the accepted requests. The goal of the algorithm is to minimize the length of its route plus the penalties of rejected requests. We benchmark against a prophet that sees all requests in advance, and
thus returns an optimal offline prize-collecting traveling salesman (PC-TSP) solution. Given a single sample from each request distribution, we obtain a competitive ratio of $2+\sqrt2 \approx 3.414$. We then show how to convert any deterministic polynomial-time $\rho$-approximation for offline PC-TSP into a polynomial-time single-sample online algorithm with competitive ratio $\alpha(\rho)+\eps$ for every fixed $\eps>0$, where $\alpha$ is a function of $\rho$ with $\alpha(1) = 2+\sqrt2$. Applying the best known offline bound, $\rho\approx1.556$, gives $\alpha(\rho)\approx4.064$. Finally, we prove a lower bound of roughly $1.390$ on the competitive factor of every online algorithm, even with full distributional information.
\end{abstract}

\section{Introduction}\label{sec:intro}

In many e-commerce services, customers can return purchased goods by asking the goods to be picked up at their location. A traveling salesman problem (TSP) would find an optimal tour to visit all such customers as cheaply as possible. However, e-commerce platforms also usually have collecting facilities, and it can be advantageous to offer discounts or promotions to some customers and ask them to return their goods to the collecting point, instead of visiting their home locations. 

Such decisions are usually made as requests arrive, without the knowledge of future customer arrivals. Motivated by this challenge, we formulate an online pickup routing problem that sequentially decides whether to accept or reject pickup requests as they arise in real time. We begin by introducing the offline version of this problem.

Let $(V \cup \{r\}, d)$ be a finite metric space with a (symmetric) distance $d$ and a root \textit{depot location} $r\notin V$. The \textit{Rooted Metric Prize-Collecting TSP} (PC-TSP) is a variant of the TSP in which the tour originates at $r$, each customer location $v\in V$ has a corresponding penalty $w(v)$, and a tour can skip $v$ by paying the penalty $w(v)$. The objective is to construct an $r$-rooted tour that minimizes the tour length with respect to $d$, plus the sum of the penalties incurred. The current state-of-the-art approximation algorithm has a guarantee of $\approx 1.556$ \cite{Li26}.

Jaillet and Lu~\cite{JailletLu} analyzed an online PC-TSP with release dates under worst-case inputs. In their setting, each request has a release time after which the request can be served. The algorithm must make an immediate accept/reject decision upon observing a request, and the objective is to minimize the amount of time it takes to serve all accepted customers and return to the origin (total makespan) plus rejection penalties.

They proved that no constant competitive ratio algorithm exists against the optimal offline benchmark. This holds even if all release dates are arbitrarily close to $0$, and the vehicle is allowed to take an optimal tour after the online algorithm makes all sequential accept/reject decisions. 

Motivated by their work, we study an online version of PC-TSP where we make all sequential accept/reject decisions before serving accepted customers. In particular, we ask the following question.
\begin{quote}\textit{
    Is a constant competitive ratio attainable if requests are drawn independently from known distributions?
    }
\end{quote}
To formalize this question, we introduce \textit{Prophet PC-TSP}, an online PC-TSP with a fixed number of decision epochs, $n$, and known distributions $(D_i)_{i\in[n]}$. At epoch $i$, request $Y_i$ arrives according to the distribution $D_i$, independent of future and past requests. Here $Y_i$ is supported on $V \cup \{\perp\}$, with $\perp$ denoting no request arrival. 

Initially, the online algorithm does not know the instantiations of the requests.
Instead, in each epoch $i=1,\ldots, n$, it observes $Y_i$, and irrevocably decides to accept or reject the request $i$. If the request is rejected, the algorithm immediately pays the corresponding rejection penalty $w(Y_i)$. After observing all decision epochs, the algorithm constructs an $r$-rooted tour that visits the locations of all accepted requests. The objective is to minimize the expected total routing distance plus the rejection penalties. We benchmark against the expected value of the optimal offline PC-TSP induced by $(Y_i)_{i \in [n]}$, which we call the ``prophet benchmark''.

We develop online algorithms for Prophet PC-TSP that answer the above question affirmatively. 
Specifically, against the prophet benchmark, we attain a constant competitive ratio in polynomial time. Moreover,
our online algorithm works even if the distributions are \textit{unknown} and we are only given a single sample $X_i$ drawn independently from each $D_i$. Thus, our approach and result can be seen as a single-sample prophet inequality for a minimization problem.

Azar et al.~\cite{AKW14} introduced single-sample prophet inequalities and reduced them to designing order-oblivious secretary algorithms.
There are also recent works showing how single-sample prophet inequalities imply secretary guarantees, e.g.\ \cite{abdi2026strongmatroidsecretaryconjecture,CDF22,singla2026matroidsecretaryconjecturetrue}.
However, as with most of the prophet literature, all of these works consider maximization problems. While
prophet minimization problems have previously been studied, past results \cite{LM24, LM25, FrendreissProphetsIP} consider
settings where restricting the allowable distributions is necessary to attain constant competitive ratios. In contrast, we study a minimization problem for which a constant competitive ratio is attainable unconditionally, even with only single sample access.

\subsection{Our Results}

We first provide an information theoretic competitive ratio that ignores issues of computational efficiency.
\begin{theorem}[Information-theoretic guarantee]\label{thm:intro-exact}
There is a single-sample algorithm for Prophet PC-TSP with competitive ratio $2+\sqrt{2} \approx 3.414$ using one call to an optimal offline PC-TSP solution.
\end{theorem}
We can also ensure that our online algorithm is computationally efficient with
a slightly larger competitive ratio. Specifically, we provide
a black-box reduction that takes a $\rho$-approximation algorithm for the offline PC-TSP,
and designs an algorithm for Prophet PC-TSP that is $(\alpha(\rho)+\eps)$-competitive for every fixed $\eps>0$, where $\alpha$ is a function of $\rho$ satisfying $\alpha(1) = 2+\sqrt2$. Note that attaining $\rho < 123/122 \approx 1.008$ is NP-hard
\cite{karpinski2015}.
\begin{theorem}[Polynomial-time guarantee]\label{thm:intro-efficient}
Suppose the offline PC-TSP admits a deterministic polynomial-time $\rho$-approximation, with $\rho\ge1$. For every fixed $\eps>0$, there is a polynomial-time single-sample algorithm for Prophet PC-TSP with competitive ratio
\begin{equation}\label{eq:c-rho}
 \alpha(\rho)+\eps,\qquad
 \alpha(\rho):=\frac{\rho+3+\sqrt{\rho^2+6\rho+1}}2.
\end{equation}
\end{theorem}
The $1.599$-approximation of Blauth, Klein, and N{\"a}gele~\cite{BKN} gives $\alpha(1.599)\approx4.113$; the bound of Li~\cite{Li26}, $\rho\approx1.556$, gives $\alpha(\rho)\approx4.064$. The error $\eps$ comes from a discretization step, and can be made arbitrarily
small at the expense of the algorithm's runtime. We prove \Cref{thm:intro-efficient} in \Cref{sec:efficient_algorithm}. 

Although we proved the bound for a deterministic PC-TSP approximation algorithm, we can replace it with a randomized approximation algorithm and obtain the same competitive ratio. Since the algorithm only makes a single call to the approximation algorithm, we can attain the competitive guarantee conditioned on a single run of the approximation algorithm. The above guarantee holds for any $\rho$-approximate PC-TSP tour, so averaging over the approximation algorithm's internal randomness and taking the expectation yields the same competitive guarantee.

\paragraph{Tightness and lower bounds.}
As we argue in \Cref{app:lower}, the $2+\sqrt2$ analysis is tight for the algorithm of \Cref{thm:intro-exact},
even when there is a single deterministic request.
In addition, we prove the following lower bound, which holds for all online algorithms,
even those with full knowledge of the distributions:
\begin{theorem}[Full-information lower bound]\label{thm:lower}
Let $\gamma_{\mathrm E}\approx0.5772$ be the Euler--Mascheroni constant. For every
\[
 \alpha<\frac{1}{1-\tfrac12e^{-\gamma_{\mathrm E}}}\approx1.390,
\]
there is a Prophet PC-TSP input on the (finite) line-metric such that no online algorithm
has a competitive ratio smaller than $\alpha$. This holds even when the online algorithm
has full knowledge of the distributions the requests are drawn from.
\end{theorem}

\paragraph{Model extensions.}
In \Cref{app:arrivals}, we extend our positive results to random request-dependent penalties and finite-intensity Poisson arrivals. The algorithm in the latter model also uses single samples, which in this case is an independent draw of the entire Poisson arrival process.

\subsection{Technical Overview}

Our approach is inspired by Shmoys and Talwar's \textit{a priori} TSP algorithm \cite{ST_2008}. In this problem,
there is again a finite metric space $(V \cup \{r\}, d)$ with a (symmetric) distance $d$ and a root \textit{depot location} $r\notin V$.
Now, each location $v \in V$ is \textit{active} independently with probability $p_v$, where being active indicates the location requires a visit, and $r$ is always assumed to be active. Before observing which locations are active,  the algorithm commits to a ``master tour'' over $ V \cup \{ r \} $. Then, the executed tour follows the master tour, yet is allowed to skip inactive locations. The objective is to minimize the expected distance of the executed tour. Shmoys and Talwar gave a $4$-approximation. Their algorithm simulates active locations $S \subseteq V \cup \{r\}$, and constructs a minimum spanning tree (MST) on $S \cup \{r\}$. Then, each $v \in  V \setminus S$ is connected to the closest location in this MST as a leaf, and the master tour is then induced by ``doubling'' all edges. 

If $A$ denotes the (truly) active locations, they must bound the contributions to
the executed tour from $A \setminus S$.
Writing $d(j, S \setminus \{j\})$ for the shortest distance between location $j$ and $S \setminus \{j\}$,
they bound these by  $\sum_{j \in A \setminus \{r\}} 2 \cdot d(j, S \setminus \{j\})$.
For each customer location $j \in V$, $d(j, S \setminus \{j\})$ and the indicator for $j \in S$ are independent random variables,
and so they can use this to argue that 
\begin{equation} \label{eqn:shmoys_independence}
\E_{S,A} \left[\sum_{j \in A \setminus \{r\}} d(j, S \setminus \{j\}) \right] = \E_{A} \left[\sum_{j \in A \setminus \{r\}} d(j, A \setminus \{j\}) \right],
\end{equation}
which quickly completes their argument since $\sum_{j \in A \setminus \{r\}} d(j, A \setminus \{j\})$ is a lower bound on the optimum TSP solution on $A$.

\subsubsection{Our algorithm.}
We first focus on a ``baseline'' information theoretic algorithm which is $5$-competitive for prophet PC-TSP,
and already highlights some new technical challenges.
In the \textit{offline} stage, the simulated samples $\bm{X} = (X_i)_{i\in[n]}$ are drawn independently via $(D_i)_{i\in[n]}$, and we
construct an optimal offline PC-TSP on $\bm{X}$. This includes an optimal TSP tour that starts and ends
at $r$ and visits some subset of the requests' locations.
We denote by $A(\bm{X})$ the set of all locations visited
by this tour, including the depot.
This initial TSP tour forms the ``backbone'' of our solution, and so our algorithm incurs a base cost equal
to the length of this tour, which we denote by $\TSP(A(\bm{X}))$.

Now, for the \textit{online} stage, whenever a real request $i$ draws location $Y_i = v$, the algorithm computes
any $u \in A(\bm{X})$ that is as close to $v$ as possible. If $w(v) < 2 d(v, A(\bm{X}))$, then $i$ is rejected,
and the online algorithm pays $w(v)$. Otherwise, the algorithm augments the sampled tour by adding the ``round trip'' $(u,v,u)$ to it. After averaging over $\bm{X}$ and $\bm{Y}$,
we can express the expected value of our algorithm's solution as
\begin{equation} \label{eqn:intro_cost_decomposition}
 \E[\TSP(A(\bm{X}))]
 +\sum_{i=1}^n \E[h(Y_i,\bm{X})],
\end{equation}
where $h(Y_i, \bm{X}) := \min\{w(Y_i), 2d(Y_i, A(\bm{X}))\}$.
The main task for our baseline algorithm is to analyze the expected value of the rightmost sum.

\subsubsection{Bounding the remaining sum.} 
In contrast to \cite{ST_2008}, changing a single sample $X_i$
can affect which other locations are visited by the optimal
PC-TSP solution on $\bm{X}$. Thus, we cannot directly apply
the independence argument of \eqref{eqn:shmoys_independence}.

Instead, we first apply an exchange argument. Let $\bm{X}^{(i)}$
be the request vector obtained from $\bm{X}$ by replacing $X_i$
with $Y_i$. By exchanging $X_i$ and $Y_i$, we get
$\E[h(Y_i,\bm{X})]=\E[h(X_i,\bm{X}^{(i)})]$, and so
we are left with bounding
$
 \sum_{i=1}^n \E[h(X_i,\bm{X}^{(i)})].
$
We argue that for any instantiation of $\bm{X}$ and $\bm{Y}$,
\begin{equation} \label{eq:containment_special_case}
    \sum_{i=1}^n \min\{w(X_i), 2d(X_i, A(\bm{X}^{(i)}))\} \le 4  \TSP(A(\bm{X}))+ \sum_{i\in[n]: X_i \not\in A(\bm{X})}w(X_i).
\end{equation}
Let $S$ be the requests $i$ whose locations $X_i$ are in $A(\bm{X})$, and thus visited by an optimal TSP tour $T^*$ on $A(\bm{X})$ of length $\TSP(A(\bm{X}))$. Since each
term in the sum is at most $w(X_i)$, the core inequality
we must show is that
\begin{equation} \label{eqn:key_inequality}
    \sum_{i \in S} \min\{w(X_i), 2d(X_i, A(\bm{X}^{(i)}))\} \le  4  \TSP(A(\bm{X})).
\end{equation}
The main challenge in proving \eqref{eqn:key_inequality} is
that each term in the sum depends on an optimal PC-TSP solution
on a different request vector. Our key observation is that
we can use the optimality of the PC-TSP solution on a single
replacement vector $\bm{X}^{(i)}$ to bound a collection of
these terms by four times the length of a tour segment
of $T^*$. We can then chain these bounds together to obtain
\eqref{eqn:key_inequality}.

More precisely, we may assume $S=\{1,\ldots,|S|\}$ and that the requests in $S$ are indexed
in the order in which $T^*$ visits their locations,
breaking ties arbitrarily.
Starting with the first request $1$ in this order, consider the
tour segment of $T^*$ from $X_1$ to the location of the first subsequent
request $j \in S$ for which $X_j\in A(\bm{X}^{(1)})$, or to the final
occurrence of $r$ in $T^*$ if no such request exists, in which case $j := |S| +1$.
Let $t$ be the length of this segment.

Consider now the optimal PC-TSP solution on $\bm{X}^{(1)}$.
By our choice of $j$, this solution's tour visits the location at
which the segment ends but rejects every intervening request
$1<k<j$, since $X_k\notin A(\bm{X}^{(1)})$ and $X_k$ is
unchanged in $\bm{X}^{(1)}$. However, we could augment its tour by traversing
the segment of $T^*$ backward and then forward, thereby serving
all intervening requests at an additional routing cost of $2t$.
By optimality of the PC-TSP solution on $\bm{X}^{(1)}$, we must
therefore have that
$$
 \sum_{k=2}^{j-1}w(X_k)\le 2t.
$$
Next, since the segment starts at $X_1$ and ends at a location
in $A(\bm{X}^{(1)})$, we have that
$d(X_1,A(\bm{X}^{(1)}))\le t$.
Putting these bounds together, we obtain
\[
 \sum_{k =1}^{j-1}  \min\{w(X_k), 2d(X_k, A(\bm{X}^{(k)}))\}
 \le 2d(X_1, A(\bm{X}^{(1)})) +\sum_{k=2}^{j-1} w(X_k)
 \le 4t.
\]
Thus, we have bounded the first $j-1$ terms of
\eqref{eqn:key_inequality}. If $j\le |S|$, we repeat
the argument starting at request $j$, now using the optimal
PC-TSP solution on $\bm{X}^{(j)}$. Continuing in this way,
we bound each term exactly once, and the corresponding tour
segments have total length at most $\TSP(A(\bm{X}))$.
This proves \eqref{eqn:key_inequality}, and hence
\eqref{eq:containment_special_case}. Combined with the
exchange argument and \eqref{eqn:intro_cost_decomposition},
this gives a $5$-competitive algorithm.
\subsubsection{Scaling factor improvement.}
To improve upon the $5$-competitive algorithm, observe that
there is an imbalance between the coefficients on the RHS
of \eqref{eq:containment_special_case}, namely a factor of
$4$ on the routing cost and a factor of $1$ on the rejection
penalties. This motivates us to introduce a multiplier
$\lambda\ge1$ and compute an optimal PC-TSP solution on
$\bm{X}$ with the rejection penalties artificially scaled
up to $\lambda\cdot w$, while keeping the online stage unchanged.
Revisiting the above argument, we still consider tour segments
of the unscaled optimal tour $T^*$, but now determine their
endpoints using the optimal PC-TSP solutions on the replacement
vectors with scaled penalties. Optimality of these solutions
allows us to bound the total unscaled rejection penalty of
the intervening requests by $2t/\lambda$, improving the factor
of $4$ to $2+2/\lambda$.
Although this can increase the backbone cost, an appropriate
choice of $\lambda$ gives a $(2+\sqrt{3})$-competitive algorithm.
By further randomizing the choice of $\lambda$, we obtain
better control over the expected backbone cost and achieve
the claimed competitive ratio of $2+\sqrt{2}$.

\subsubsection{Utilizing an approximate PC-TSP solution.} 
To make the online algorithm run in polynomial time, we have to use an approximation algorithm. The major challenge is that proving the bound described in \eqref{eqn:key_inequality} requires a structural \textit{walk property}: 
\begin{quote}
\emph{
Given a PC-TSP tour $T^*$, consider a walk $\gamma$ that begins at a location in $T^*$ and visits a subset of locations not visited by $T^*$. The sum of rejection penalties for locations visited by $\gamma$ that are not visited by $T^*$ is less than or equal to twice the length of $\gamma$.       
}
\end{quote}
This property trivially holds if a PC-TSP tour is optimal; if it doesn't hold, we can construct a better solution by doubling $\gamma$ and adding it to $T^*$. However, this property may not hold for approximate PC-TSP solutions. Therefore, we develop a polynomial-time repair algorithm that takes a solution as input and outputs another solution that satisfies the walk property at equal or lesser cost.

Our algorithm aggregates the nodes visited by $T^*$ into a super-node $z$. We seek a path $\gamma$ starting at $z$ and going through unvisited nodes, such that twice the path length is less than the sum of visited location penalties. Instead of searching for a path, our algorithm outputs a tree rooted at $z$; this achieves the same goal, since the walk property can be generalized to trees. We adapt the IterPCA algorithm \cite[Theorem~3.1]{DFPS} for this purpose.

\subsection{Further Related work}

The PC-TSP was formulated by Balas \cite{Balas_1989}. Bienstock et al.\ \cite{BGSL_1993} developed a $2.5$-approximation through rounding the solution of a linear relaxation. Subsequent work includes \cite{GW95, Goemans_2009,ABHK11,BKN}, and the current best-known approximation guarantee is roughly $1.556$ \cite{Li26}. 

There have been studies on problems similar to the online version of PC-TSP. Jaillet and Lu \cite{JL_2011} developed a roughly $2.28$-competitive algorithm for the \textit{TSP with Flexible Service}. Ausiello et al.\ \cite{ABL_2008} studied a model with quota constraints and obtained a $7/3$-competitive algorithm. Wen et al.\ \cite{WXZ_2015} analyzed a model with service deadline constraints and showed that no constant competitive ratio exists for a general metric space. However, many of these online PC-TSP models allow the requests to be accepted anytime after the arrival of the new request. Moreover, the algorithm makes dynamic routing decisions as requests arrive, in contrast to our model. 
Most importantly, the request arrivals in the above studies are adversarial, which is different from our setting. 

Another related model to our problem is the universal TSP; the algorithm constructs a master tour over all nodes, but only a subset of ``active'' nodes require a visit. The nodes are visited in the order specified by the master tour, skipping inactive nodes. The objective is to minimize the worst case ratio between the tour induced by the master route and the optimal TSP tour for any subset of active nodes.
Bartholdi et al.\ introduced the model and proved their approach is $O(\log n)$ competitive \cite{BP_1982,BPCW_1983,PB_1989}; subsequent work includes \cite{GHR_2006, HKL_2006,JLNRS_2005}, and more recently Gorodezky et al.\ \cite{GKSS_2010} proved a lower bound of $\Omega(\log n)$-competitiveness on a metric space.

While universal TSP includes adversarial node activation, Jaillet \cite{Jaillet_1985} introduced the probabilistic TSP (or a priori TSP), wherein the node activation depends on a known distribution. A series of studies followed \cite{Jaillet_1988, BJO_1990, BH_1993, Jaillet_1993, SS_2008, GGLS}; Shmoys and Talwar~\cite{ST_2008} obtained a $4$-approximation in the setting where each node activates independently, the typical assumption. Continuing in this vein, van Zuylen \cite{Zuylen_2011} obtained a $6.5$-approximate deterministic algorithm. The current state-of-the-art result is by Blauth et al.\ \cite{BNPV_2023} obtaining an approximation ratio of $3.1$ by taking a sample from a different distribution that is modified from the node activation distribution. 
There are also studies on asymmetric edge weights \cite{CPT_2025} and for similar graph combinatorial problems, e.g.\ \cite{BJO_1990, GPRS_2004, RS_2006, GGLS, Jaillet_1993}. 

The classical prophet inequality setting considers $n$ independent random variables, $X_1,...,X_n$, presented sequentially to the algorithm. When observing the realization of $X_t$, the algorithm may stop and accept the value or continue to step $t + 1$, with the objective of maximizing the expected accepted value. Krengel and Sucheston \cite{KS_1977} and Samuel-Cahn \cite{Samuel-Cahn_1984} studied this problem, proving the competitive ratio of $1/2$. The i.i.d.\ case was studied by \cite{HK_1982, Abolhassani_et_al_2017, CFHOV_2017}, with Correa et al.\ \cite{CFHOV_2017} obtaining a competitive ratio of $1-1/e$ for a nonadaptive algorithm and $0.745$ for an adaptive algorithm, with both being tight. Prophet inequalities have been studied under variety of settings, including bipartite and non-bipartite matching \cite{AHL_2012,brubach2024offline, pollnerGig2024, macrury_contention_2023, macruryinduction2023,  GW_2023,EFGT_2022, nuti2026stationary}, combinatorial allocations \cite{AHL_2012, Dutting_2020, CC_2023, dutting2017prophetinequalitieseasystochastic, macrury2026efficient}, and matroid/knapsack constraints \cite{KW_2012, Ehsani2017, jiang2023tight}.

While the standard prophet inequality assumes full access to the distributions, single-sample variants only allow an algorithm to access a sampling oracle once for each distribution. Azar et al.\ \cite{AKW14} introduced this problem. Correa et al.\ \cite{CDFS_2019} studied the single-choice model with unknown i.i.d.\ random variables and developed an $(1-1/e)$-competitive algorithm that only requires $n-1$ samples from the distribution. Rubinstein et al. \cite{RWW20} later attained $1/2$-competitive ratio for the non-i.i.d.\ case with only a single sample from each distribution. When the distributions are i.i.d., \cite{RWW20} improved the competitive ratio to $0.745$ with a factor $1+\eps$ for $\eps > 0$ while requiring only $O(n)$ samples from the i.i.d.\ distribution.

\section{Preliminaries}
Let $(V \cup \{r\},d)$ be a finite metric space 
consisting of \textit{potential customer locations} $V$, and a \textit{depot} $r\notin V$. In addition, we have a \textit{penalty
function} $w:V\to\mathbb{R}_{\ge 0}$. 
An instance of the (offline) PC-TSP is represented by an $n$-dimensional
\textit{request vector} $\bm{x}=(x_1,\ldots,x_n)\in V^n$,
and we denote $[n] = \{1, \ldots , n\}$ for convenience. For each $v \in V \cup \{r\}$ and non-empty $R \subseteq V\cup\{r\}$, we define $d(v,R)$ to be the shortest distance from location $v$ to $R$ with respect to metric $d$;
that is,
$
    d(v,R):=\min_{u\in R}d(v,u).
$

A \textit{walk} is a sequence of locations $(v_1,...,v_q)$, in which $v_1,...,v_q \in V \cup \{r\}$.
We say that the walk \textit{visits} $v \in V$, provided $v_j = v$ for some $j \in [q]$. Denote by $\vis(W) \subseteq V \cup \{r\}$ the subset of locations visited by $W$. The \textit{length} of the walk is $c(W) := \sum_{k=1}^{q-1}d(v_k,v_{k+1})$. 
A \textit{tour} is a walk that starts and ends at the same location (i.e.,  $v_1 = v_q$), and an \textit{$r$-rooted tour} is a tour that starts and ends at $r$ (i.e., $v_1 = v_q = r$). We call a contiguous subsequence of a tour a \textit{tour segment}; a tour segment need not start and end at the same location. A \textit{path} is a walk with no repeated locations (i.e., $v_j \neq v_{k}$ for all distinct $j,k \in [q]$). 

A PC-TSP solution is specified by a subset $I \subseteq [n]$ of \textit{accepted requests},
and an $r$-rooted tour $T$ beginning and ending at $r$ that visits $x_i$ for each $i \in I$. The cost of the solution
is $$c(T) + \sum_{i \in [n]: i \notin I} w(x_i).$$ 
For each $\lambda \ge 1$, we denote $\OPT_{\lambda}(\bm{x})$ as the minimum value of a PC-TSP solution with penalty function $\lambda \cdot w$,
where we overload notation slightly and set $\OPT(\bm{x})=\OPT_1(\bm{x})$ to be the usual minimum when $\lambda =1$.

Finally, we denote $A_\lambda(\bm{x}) \subseteq V\cup\{r\}$ as the set of locations, including the depot, visited by the tour of an optimal PC-TSP solution with penalty function $\lambda \cdot w$ and request vector $\bm{x}$, with ties resolved by an arbitrary fixed rule.
For $R \subseteq V\cup\{r\}$, we also denote $\TSP(R)$ as the length of the optimal TSP
tour on locations $R$ starting and ending at $r$. 

\paragraph{The online problem with single samples.}
There are $n$ \textit{requests}, specified by $\bm{Y}=(Y_1,\ldots,Y_n)$,
where each $Y_i$ is independently drawn from a distribution $D_i$
supported on $V\cup\{\perp\}$. Here $\perp$
is a special symbol denoting the absence of a request, where we say $i$ is \textit{null} if $Y_i = \perp$, and set $w(\perp)=0$ by convention.
We extend the offline definition to request vectors containing null entries by ignoring those entries.

Initially, the \textit{online algorithm} does \textit{not} know the distributions $(D_i)_{i \in [n]}$,
and instead only receives  a sample $\bm{X} = (X_1, \ldots , X_n)$ drawn independently and identically as $\bm{Y}$.
In \textit{epoch} $i=1, \ldots, n$, the online algorithm observes the instantiation of $Y_i$.
If $Y_i = \perp$, the algorithm must reject $i$; otherwise, if $Y_i \neq \perp$,
it makes an \textit{irrevocable decision} to accept or reject $i$. 
If it rejects $i$, it incurs a penalty $w(Y_i)$. Otherwise, an accepted request must be visited by the final tour.
Specifically, after all requests are processed,
if $I\subseteq[n]$ denotes the accepted requests, then it must compute
a tour $T$ starting and ending at $r$ that visits each $Y_i$ for $i \in I$. If $c(T)$ denotes the length of this tour then the cost of the algorithm's solution is
\[
    \ALG:=c(T)+\sum_{i \in [n]: i \notin I}w(Y_i).
\]
For $\alpha \ge 1$, we say that an algorithm is $\alpha$-competitive if
$
    \E[\ALG]\le \alpha \cdot \E[\OPT(\bm{Y})],
$
where the left-hand side (LHS) expectation is over $\bm{X}, \bm{Y}$, as well as any randomized decisions made by the algorithm, and the right-hand side (RHS) expectation is over $\bm{Y}$.
The goal of the online problem is to design an online algorithm which is $\alpha$-competitive for $\alpha$ as small as possible.

\section{Proof of \Cref{thm:intro-exact}: Exact Algorithm}\label{sec:exact}

We first prove \Cref{thm:intro-exact}, allowing exact offline optimization. The algorithm has one parameter: the distribution of a multiplier $\Lambda\ge1$, drawn independently of the requests. We leave this distribution unspecified for now, and later motivate
its choice after upper bounding the value of our algorithm's solution. 
\begin{algorithm}[H]
\caption{Single-sample routing with exact offline optimization}\label{alg:exact}
\begin{algorithmic}[1]
\Require Simulated requests $\bm{X}$ and a fixed distribution for $\Lambda\ge1$.
\State Initialize $I\gets\varnothing$.
\State Draw $\Lambda$ independently of $\bm{X},\bm{Y}$.
\State Compute an optimal PC-TSP solution $T$ on $\bm{X}$ with penalties $\Lambda \cdot w$, and record the set $A_\Lambda(\bm{X}) \subseteq V\cup\{r\}$ with $r \in A_{\Lambda}(\bm{X})$.
\For{each nonnull actual request $Y_i=v$, in arrival order}
\If{$2d(v,A_\Lambda(\bm{X}))\le w(v)$}
    \State Accept request $i$, set $I\gets I\cup\{i\}$, and choose a nearest
    location $u\in A_\Lambda(\bm{X})$ to $v$; record the round trip $(u,v,u)$.
 \Else
  \State Reject the request and pay $w(v)$.
 \EndIf
\EndFor
\For{each accepted request $i \in I$ with $Y_i=v$}
    \State Let $u\in A_\Lambda(\bm{X})$ be the nearest location chosen when $i$ was accepted.
    \State Insert the round trip $(u,v,u)$ into $T$ at an occurrence of $u$.
\EndFor
\State \Return the accepted request set $I$ and the $r$-rooted tour $T$.
\end{algorithmic}
\end{algorithm}

Let us denote $\ALG$ as the cost of the algorithm's solution when executed using $\Lambda$, $\bm{X}$,
and $\bm{Y}$. We first provide a simple deterministic upper bound on $\ALG$. To state this,
it will be convenient to introduce the following definition for a particular instantiation of $\Lambda$ and $\bm{X}$. For a fixed $\lambda\ge1$, request vector $\bm{x}=(x_i)_{i \in [n]}$ and $v \in V$, define
\begin{equation}\label{eq:exact-h}
 h_{\lambda}(v,\bm{x})=\min\{w(v),2d(v,A_\lambda(\bm{x}))\},
 \qquad h_\lambda(\perp,\bm{x})=0.
\end{equation}
Observe that if request $i$ is accepted given its location $Y_i$, its recorded trip has length $h_{\Lambda}(Y_i,\bm{X})$; if it is rejected, this quantity is its penalty. All recorded round trips start and end on the initial sampled tour, and so they can be inserted into it.
This results in the following upper bound,
where the first term pays for the entire sampled tour, and the second pays for the actual requests. 
\begin{proposition}[Proof in \Cref{pf:prop:basic_upper_bound}] \label{prop:basic_upper_bound}
    $\ALG = \TSP(A_\Lambda(\bm{X}))
 +\sum_{i=1}^n h_\Lambda(Y_i,\bm{X}).$
\end{proposition}
By taking expectations in \Cref{prop:basic_upper_bound} over $\bm{X},\bm{Y}$ and $\Lambda$,
\begin{equation}\label{eq:exact-accounting}
 \E[\ALG] =
 \E\!\left[\TSP(A_\Lambda(\bm{X}))\right]
 +\E\!\left[\sum_{i=1}^n h_\Lambda(Y_i,\bm{X})\right].
\end{equation}
In order to bound the RHS of \eqref{eq:exact-accounting}, we next apply
an exchange lemma to convert each $\E\!\left[h_\Lambda(Y_i,\bm{X})\right]$
term for $i \in [n]$. Let $\bm{X}^{(i)}$ be $\bm{X}$ with coordinate $i$ replaced by $Y_i$. 
Since $Y_i$ and $X_i$ are i.i.d. and independent of the other coordinates $j \neq i$,
the following is easily seen to hold:
\begin{proposition}[Proof in \Cref{pf:lem:exchange}]\label{lem:exchange} 
Fix $\lambda\ge1$. Then, for each $i \in [n]$,
$
 \E\!\left[h_\lambda(Y_i,\bm{X})\right]
 =\E\!\left[h_\lambda(X_i,\bm{X}^{(i)})\right],
$
where the expectations are over $\bm{X}$ and $\bm{Y}$.
\end{proposition}

After applying \Cref{lem:exchange} to \eqref{eq:exact-accounting} for each $i \in [n]$, and averaging over $\Lambda$, we get that
\begin{equation}\label{eq:exact-exchanged}
 \E[\ALG] =
 \E\!\left[\TSP(A_\Lambda(\bm{X}))\right]
 +\E\!\left[\sum_{i=1}^n h_\Lambda(X_i,\bm{X}^{(i)})\right].
\end{equation}
We next bound the two terms of the RHS of~\eqref{eq:exact-exchanged} separately.  For the first bound, an arbitrary request vector $\bm{x}$ is fixed and the expectation is only over the multiplier $\Lambda$. By carefully choosing the distribution of $\Lambda$ to depend on some fixed $b \ge 1$,
we are able to ensure that $\E_{\Lambda}[\TSP(A_\Lambda(\bm{x}))]$ is equal to $\OPT_b(\bm{x})$, the minimum value of a PC-TSP tour
with request vector $\bm{x}$ and scaled penalties $b \cdot w$. The former term does \textit{not} include any penalty terms, whereas the latter term does.
However, $\Lambda \ge b$, and so $\TSP(A_\Lambda(\bm{x})) \ge \TSP(A_{b}(\bm{x}))$. Thus, the following lemma uses the (on average) larger length of $\TSP(A_\Lambda(\bm{x}))$ 
to pay for the penalty terms of $\OPT_b(\bm{x})$.
\begin{lemma}[Proof in \Cref{sec:backbone}]\label{lem:exact-length}
Fix $b\ge1$, and set $\Lambda=\frac bU$, where $U \in (0,1)$ is drawn uniformly. 
Then, $\Prb(\Lambda\ge t)=b/t$ for each $t \ge b$, and $\E[2/\Lambda]=1/b$.
Moreover, for any request vector $\bm{x}=(x_i)_{i\in[n]}$,
\begin{equation}\label{eq:exact-identity}
 \E_\Lambda[\TSP(A_\Lambda(\bm{x}))]=\OPT_b(\bm{x}).
\end{equation}
\end{lemma}
The next bound is entirely deterministic.
\begin{lemma}[Proof in \Cref{sec:charges}]\label{lem:containment}
Fix $\lambda\ge1$ and any request vectors $\bm{x}=(x_i)_{i\in[n]}$ and $\bm{y}=(y_i)_{i\in[n]}$. For each $i\in[n]$, let $\bm{x}^{(i)}$ be $\bm{x}$ with coordinate $i$ replaced by $y_i$. Then,
\begin{equation}\label{eq:containment}
 \sum_{i=1}^n h_\lambda(x_i,\bm{x}^{(i)})
 \le\left(2+\frac2\lambda\right)\TSP(A_1(\bm{x}))
       +\sum_{i\in[n]:\,x_i\notin A_1(\bm{x})}w(x_i).
\end{equation}
\end{lemma}
Given these lemmas, the proof of \Cref{thm:intro-exact} follows easily.

\begin{proof}[Proof of \Cref{thm:intro-exact} assuming \Cref{lem:exact-length} and  \Cref{lem:containment}] \label{pf:intro-exact}
Let us set $C= \TSP(A_1(\bm{X}))$, as well as $P=\sum_{i:\,X_i\notin A_1(\bm{X})}w(X_i)$
for convenience, such that $\OPT(\bm{X}) = C +P$, and $\E[\OPT(\bm{X})] = \E[C] + \E[P]$ is the value
we must compare our algorithm's performance against. By setting $b = 1+\sqrt2$, and defining
the distribution of $\Lambda$ using $b$ as specified in \Cref{lem:exact-length}, we shall
prove that
\begin{equation}\label{eqn:target_bound_final_thm}
\begin{aligned}
 &\E\!\left[\TSP(A_\Lambda(\bm{X}))\right]
 +\E\!\left[\sum_{i=1}^n h_\Lambda(X_i,\bm{X}^{(i)})\right] \le\left(3+\frac1b\right)\E[C]+(b+1)\E[P].
\end{aligned}
\end{equation}
Since $b+1 = 3+\frac1b = 2 +\sqrt{2}$, this will complete
the proof of the theorem, due to \eqref{eq:exact-exchanged}.
For the leftmost term on the LHS of \eqref{eqn:target_bound_final_thm}, we can apply 
\Cref{lem:exact-length} to get that
\begin{equation} \label{eqn:exact_restated}
    \E_\Lambda[\TSP(A_\Lambda(\bm{X}))\mid \bm{X}]=\OPT_b(\bm{X}).
\end{equation}
On the other hand,
\begin{equation} \label{eqn:exact_upper_bound}
    \OPT_b(\bm{X}) \le \TSP(A_1(\bm{X})) + b \sum_{i \in [n]:\,X_i\notin A_1(\bm{X})}w(X_i).
\end{equation}
This is because the RHS of the inequality is the cost of a particular PC-TSP solution on $\bm{X}$ with penalty function $b \cdot w$, while the LHS of the inequality is the optimal PC-TSP cost for $\bm{X}$ 
with penalty function $b \cdot w$. Thus, applying \eqref{eqn:exact_restated} and \eqref{eqn:exact_upper_bound}
and taking expectations over $\bm{X}$ and $\Lambda$, 
\begin{equation}\label{eqn:final_length_term}
\begin{aligned}
 \E\!\left[\TSP(A_\Lambda(\bm{X}))\right]
 &\le\E[\TSP(A_1(\bm{X}))]
     +b\cdot\E\!\left[\sum_{i\in[n]:\,X_i\notin A_1(\bm{X})}w(X_i)\right]\\
 &=\E[C]+b\cdot\E[P].
\end{aligned}
\end{equation}
For the rightmost term on the LHS of \eqref{eqn:target_bound_final_thm}, we can
apply \Cref{lem:containment} to get that
\[
\begin{aligned}
 \sum_{i\in[n]}h_\Lambda(X_i,\bm{X}^{(i)})
 \le\left(2+\frac2\Lambda\right)\TSP(A_1(\bm{X}))
 +\sum_{i\in[n]:\,X_i\notin A_1(\bm{X})}w(X_i).
\end{aligned}
\]
By taking expectations and using the independence of $\Lambda$ from $\bm{X}$ and $\bm{Y}$,
\begin{equation}\label{eq:random-h}
\begin{aligned}
 \E\!\left[\sum_{i=1}^n h_\Lambda(X_i,\bm{X}^{(i)})\right]
 &\le\left(2+\E\!\left[\frac2\Lambda\right]\right)\E[\TSP(A_1(\bm{X}))] +\E\!\left[\sum_{i\in[n]:\,X_i\notin A_1(\bm{X})}w(X_i)\right]\\
 &=\left(2+\frac1b\right)\E[C]+\E\left[P\right],
\end{aligned}
\end{equation}
where the last line applies $\E[2/\Lambda]=1/b$ from \Cref{lem:exact-length}, and the definitions of $C$ and $P$.
By combining \eqref{eqn:final_length_term} and \eqref{eq:random-h}, we recover \eqref{eqn:target_bound_final_thm} as desired.\qed

\end{proof}

\subsection{Proving \Cref{lem:exact-length}}\label{sec:backbone}
Fix a request vector $\bm{x}=(x_i)_{i\in[n]}$. First observe that if
we define the unscaled penalty term
$P(R)=\sum_{i\in[n]:x_i\notin R}w(x_i)$ for
$R\subseteq V\cup\{r\}$ with $r\in R$, then we can write
\[
 \OPT_\lambda(\bm{x})
 =\min_{R\subseteq V\cup\{r\}:r\in R}
   \bigl\{\TSP(R)+\lambda\cdot P(R)\bigr\}.
\]
Thus, as a function of $\lambda$, $\OPT_\lambda(\bm{x})$ is
nondecreasing, continuous, and piecewise affine. Since there are
finitely many such sets $R$, we can choose \textit{critical points}
$b=t_0<t_1<\cdots<t_m<t_{m+1}=\infty$, together with sets
$R_0,\ldots,R_m\subseteq V\cup\{r\}$ containing $r$, such that
\begin{equation}\label{eqn:opt_reduction}
 \OPT_\lambda(\bm{x})=\TSP(R_j)+\lambda\cdot P(R_j)
 \qquad\forall\lambda\in [t_j,t_{j+1}),\quad j=0,\ldots,m.
\end{equation}
Here the intervals and sets are chosen together from the affine
pieces of the minimum. 
Continuity ensures that each chosen set
remains optimal at the left endpoint of its interval.
Assume that $m \ge 1$, as the case of $m=0$ is immediate.

On the other hand, we can also apply continuity to argue the adjacent expressions agree at every critical
point $t_j$ for $j\in[m]$. In other words, we have that
$
 \TSP(R_{j-1})+t_j\cdot P(R_{j-1})
 =\TSP(R_j)+t_j\cdot P(R_j).
$
Rearranging, we get that for each $j\in[m]$,
\begin{equation}\label{eq:transition-main}
 \TSP(R_j)-\TSP(R_{j-1})
 =t_j\bigl(P(R_{j-1})-P(R_j)\bigr).
\end{equation}
For $j \in \{0,1,\ldots, m\}$, we next relate $R_j$ to $A_\lambda(\bm{x})$ for $\lambda\in(t_j,t_{j+1})$, 
where we recall the latter is the set of locations visited by an optimal PC-TSP solution with penalty function $\lambda \cdot w$ and request vector $\bm{x}$. In particular, it was defined via an \textit{arbitrary} fixed tie-breaking rule, and so it need not agree with $R_j$. However,
for each $\lambda\in(t_j,t_{j+1})$, it is not hard to show\footnote{Otherwise, its objective $\TSP(A_\lambda(\bm{x})) + \lambda \cdot P(A_\lambda(\bm{x}))$ would
agree with that of $R_j$ at $\lambda$ but be strictly smaller at
$\lambda - \delta$ or $\lambda + \delta$ for some $\delta >0$ with $\lambda - \delta, \lambda + \delta \in (t_j,t_{j+1})$, contradicting the optimality of $R_j$ throughout the
interval.} that $\TSP(A_\lambda(\bm{x})) = \TSP(R_j)$. Consequently, for $\lambda\in(t_q,t_{q+1})$ with
$q\in\{0,\ldots,m\}$, we can write
\begin{equation}\label{eqn:deterministic_sum_lambda}
 \TSP(A_\lambda(\bm{x}))
 =\TSP(R_q)
 =\TSP(R_0)+\sum_{j=1}^{q}
   \bigl(\TSP(R_j)-\TSP(R_{j-1})\bigr).
\end{equation}
Since $\Lambda$ has a continuous distribution, we can use \eqref{eqn:deterministic_sum_lambda} 
to get that with probability one
\begin{align}
 \TSP(A_\Lambda(\bm{x}))
 &=\TSP(R_0)+\sum_{j=1}^m
   \bigl(\TSP(R_j)-\TSP(R_{j-1})\bigr)
   \cdot\one_{\{\Lambda\ge t_j\}} \notag\\
 &=\TSP(R_0)+\sum_{j=1}^m
   t_j\bigl(P(R_{j-1})-P(R_j)\bigr)
   \cdot\one_{\{\Lambda\ge t_j\}},
 \label{eqn:random_sum_lambda}
\end{align}
where the second equality applies~\eqref{eq:transition-main}.
We also have $P(R_m)=0$. Indeed, visiting all locations gives
\[
 \TSP(R_m)+\lambda P(R_m)
 =\OPT_\lambda(\bm{x})\le\TSP(V\cup\{r\})
 \qquad\forall\lambda\ge t_m,
\]
which is possible only if $P(R_m)=0$.
Since $\Lambda=b/U$ and $U$ is uniform on $(0,1)$, for every
$t\ge b$ we have
$\Prb(\Lambda\ge t)=\Prb(U\le b/t)=b/t$.
Taking expectations with respect to $\Lambda$
in~\eqref{eqn:random_sum_lambda}, we therefore get that
\begin{align*}
 \E_\Lambda[\TSP(A_\Lambda(\bm{x}))]
 &=\TSP(R_0)+\sum_{j=1}^m
   t_j\bigl(P(R_{j-1})-P(R_j)\bigr)
   \cdot\Prb(\Lambda\ge t_j)\\
 &=\TSP(R_0)+b\bigl(P(R_0)-P(R_m)\bigr)\\
 &=\TSP(R_0)+b\cdot P(R_0)
 =\OPT_b(\bm{x}),
\end{align*}
where the last equality uses~\eqref{eqn:opt_reduction} at
$\lambda=b$.
Finally, observe that $\E[2/\Lambda]=2\E[U]/b=1/b$. \qed

\subsection{Proving a generalization of \Cref{lem:containment}}\label{sec:charges}

In this section, we develop a general setting where
the type of bound of \Cref{lem:containment} applies, as a similar argument will be needed when analyzing our polynomial-time algorithm in \Cref{sec:efficient_algorithm}. Our setting applies to an arbitrary deterministic choice of locations $R_{\lambda}(\bm{x}) \subseteq V\cup\{r\}$ with $r \in R_{\lambda}(\bm{x})$, dependent on the request vector $\bm{x}= (x_i)_{i \in [n]}$ and $\lambda \ge 1$. 
\begin{definition}[Anchor map]\label{def:anchor-map}
For a fixed $\lambda\ge1$, an \emph{anchor map} $R_\lambda$ is a deterministic rule assigning to every request vector $\bm{x}=(x_i)_{i\in[n]}$ a set $R_\lambda(\bm{x})\subseteq V\cup\{r\}$ containing $r$. Its corresponding \emph{$\tilde{h}$-function} is
\begin{equation}\label{eq:h}
 \tilde{h}_{\lambda}(v,\bm{x})=\min\{w(v),2d(v,R_\lambda(\bm{x}))\}\quad(v\in V),
 \qquad \tilde{h}_{\lambda}(\perp,\bm{x})=0.
\end{equation}
We refer to the locations of $R_\lambda(\bm{x})$ as the \emph{anchors} of $R_\lambda(\bm{x})$.
\end{definition}
For proving \Cref{lem:containment}, we shall set the anchor map $R_{\lambda}(\bm{x}) := A_{\lambda}(\bm{x})$,
recalling that $A_{\lambda}(\bm{x})$ denotes as the set of locations visited by the tour of an optimal PC-TSP solution with penalty function $\lambda \cdot w$ and request vector $\bm{x}$. Similarly, for this application,
we will set $\tilde{h}_{\lambda} := h_{\lambda}$, where $h_{\lambda}$ is as defined in \eqref{eq:exact-h}.

We now formalize a property of a general anchor map $R_{\lambda}$ which is sufficient to prove
the type of bound claimed in \Cref{lem:containment}.
\begin{definition}[Walk property]\label{def:H}
Fix $\lambda\ge1$, a request vector $\bm{x}=(x_i)_{i\in[n]}$, and a set $R_\lambda(\bm{x})\subseteq V\cup\{r\}$ containing $r$. This set satisfies the \emph{walk property for $\bm{x}$ (at scale $\lambda$),} if for every index set $I_0\subseteq\{i\in[n]:x_i\in V\setminus R_\lambda(\bm{x})\}$ and walk $\gamma$ starting in $R_\lambda(\bm{x})$ and visiting $x_i$ for all $i\in I_0$, it holds that
\begin{equation}\tag{H}\label{eq:H}
 \lambda\sum_{i\in I_0}w(x_i)\le2 c(\gamma).
\end{equation}
An anchor map $R_\lambda$ satisfies the \emph{walk property} (at scale $\lambda$), if $R_\lambda(\bm{x})$ does so for every request vector $\bm{x}$.
\end{definition}
We next argue that if the anchor map $R_{\lambda}$ satisfies the walk property \eqref{eq:H}, then the
same bound from \Cref{lem:containment} applies, with $h_{\lambda}$ replaced with
$\tilde{h}_{\lambda}$. The comparison remains against the unscaled optimal solution on $\bm{x}$. We formally state and prove this below. Since $A_{\lambda}$ satisfies the walk property \eqref{eq:H}, this will also complete the proof of \Cref{lem:containment}.
We include the details in \Cref{pf:lem:containment}.
\begin{lemma}\label{lem:structural-charges}
Fix $\lambda\ge1$ and an anchor map $R_\lambda$ satisfying~\eqref{eq:H}
on every request vector \footnote{\Cref{lem:structural-charges} in fact holds against an arbitrary $r$-rooted tour $T^*$, in which case $\TSP(A_1(\bm{x}))$
is replaced by $c(T^*)$ and $\sum_{i\in[n]:\,x_i\notin A_1(\bm{x})}w(x_i)$ is replaced by the sum of the penalties
of requests not visited by $T^*$.}. Let $\bm{x}=(x_i)_{i\in[n]}$ and
$\bm{y}=(y_i)_{i\in[n]}$ be request vectors. For each $i\in[n]$,
let $\bm{x}^{(i)}$ be $\bm{x}$ with coordinate $i$ replaced by $y_i$.
Then,
\begin{equation}\label{eq:structural-charges}
 \sum_{i=1}^{n}\tilde h_\lambda(x_i,\bm{x}^{(i)})
 \le\left(2+\frac2\lambda\right)\TSP(A_1(\bm{x}))
      +\sum_{i\in[n]:\,x_i\notin A_1(\bm{x})}w(x_i).
\end{equation}
\end{lemma}
\begin{proof}
Let $T^*=(v_1,\ldots,v_M)$ be the unscaled optimal tour used to
define $A_1(\bm{x})$, so $v_1=v_M=r$ and
$c(T^*)=\TSP(A_1(\bm{x}))$. Let
$S=\{i\in[n]:x_i\in A_1(\bm{x})\}$ be the set of request indices
whose locations are visited by $T^*$.
For the remaining requests, the definition of $\tilde h_\lambda$ gives
$
 \sum_{i\in[n]\setminus S}\tilde h_\lambda(x_i,\bm{x}^{(i)})
 \le\sum_{i\in[n]\setminus S}w(x_i).
$
This includes null requests, whose $\tilde h$-values and penalties
are zero. Thus, to complete the proof it suffices to show that
\begin{equation} \label{eqn:remaining_visited_terms}
 \sum_{i\in S}\tilde h_\lambda(x_i,\bm{x}^{(i)})
 \le\left(2+\frac{2}{\lambda}\right)c(T^*).
\end{equation}
If $S=\varnothing$, this is immediate, so assume $|S|\ge1$.
Relabeling consistently, we may assume that $S=\{1, \ldots ,|S|\}$ and that the
requests $1,\ldots,|S|$ are ordered by the first occurrence of their
locations along $T^*$. Specifically, if for each $j\in S$ we define
\[
 p(j)=\min\{p'\in[M]:v_{p'}=x_j\},
\]
then we may assume $p(1)\le\cdots\le p(|S|)$, where it will be convenient
to set $p(|S|+1)=M$. We note
that these positions may coincide when several requests occur at the same location. 

For each $j \in S$, we first bound the part of the $\tilde h$-function sum of \eqref{eqn:remaining_visited_terms} on a suitable tour segment
starting at $x_j$. Define $q(j)$ to be the
first request index $q'$ \textit{after} $j$ with $x_{q'}$ in the anchor set $R_\lambda(\bm{x}^{(j)})$.
That is,
\[
 q(j)=\min\bigl\{q'\in\{j+1,\ldots,|S|\}:
          x_{q'} \in R_\lambda(\bm{x}^{(j)})\bigr\},
\]
where $q(j) = |S| + 1$ if no such index exists.
Notice that $v_{p(q(j))}$ belongs to
$R_\lambda(\bm{x}^{(j)})$: it is $x_{q(j)}$ when $q(j)\le |S|$,
and the depot $r$ otherwise. Let
\[
 t_j=\sum_{p=p(j)}^{p(q(j))-1}d(v_p,v_{p+1})
\]
be the length of the tour segment $(v_{p(j)},\ldots,v_{p(q(j))})$.
For every $j<k<q(j)$, coordinate $k$ of $\bm{x}^{(j)}$ is still
$x_k$, and the minimality of $q(j)$ gives
$x_k\notin R_\lambda(\bm{x}^{(j)})$.
Traversing the segment in reverse starts at the anchor
$v_{p(q(j))}\in R_\lambda(\bm{x}^{(j)})$ and visits $x_k$ for
every $j<k<q(j)$. Applying the walk property~\eqref{eq:H} on the
input $\bm{x}^{(j)}$ therefore gives
\begin{equation}\label{eq:structural-interior}
 \sum_{k=j+1}^{q(j)-1}w(x_k)\le\frac{2}{\lambda}t_j.
\end{equation}
Since the tour segment starts at $x_j$ and ends at $v_{p(q(j))}\in R_\lambda(\bm{x}^{(j)})$, we also get
\begin{equation}\label{eq:structural-start}
 \tilde h_\lambda(x_j,\bm{x}^{(j)})
 \le2d(x_j,R_\lambda(\bm{x}^{(j)}))\le2t_j.
\end{equation}
Finally, using $\tilde h_\lambda(x_k,\bm{x}^{(k)})\le w(x_k)$ for each $j<k<q(j)$,
we can combine these bounds to get
\[
\begin{aligned}
 \sum_{k=j}^{q(j)-1}\tilde h_\lambda(x_k,\bm{x}^{(k)})
 &\le2t_j+\sum_{k=j+1}^{q(j)-1}w(x_k)
 \le\left(2+\frac{2}{\lambda}\right)t_j.
\end{aligned}
\]
Thus, this tour segment bounds the request-index block
$\{j,\ldots,q(j)-1\}$ in \eqref{eqn:remaining_visited_terms}.

We now chain these bounds together. Initialize $j=1$. While
$j\le |S|$, use the tour segment from position $p(j)$ to position
$p(q(j))$ to bound the terms indexed by $\{j,\ldots,q(j)-1\}$,
and then update $j$ with $q(j)$ and repeat. The tour segment includes its
endpoint at position $p(q(j))$, but the corresponding sum excludes
the index $q(j)$. Thus, successive tour segments share an endpoint,
while their request-index blocks are disjoint. Each update strictly
increases $j$, with $j+1 \le q(j)\le |S|+1$, so the update process terminates at
$j=|S|+1$.
Let $\mathcal{J}\subseteq S$ be the set of
selected indices. Their corresponding index blocks partition $S$,
and so we get that
$
 \sum_{j\in\mathcal{J}}t_j
 =\sum_{p=p(1)}^{M-1}d(v_p,v_{p+1})\le c(T^*).
$
Summing their bounds gives \eqref{eqn:remaining_visited_terms}:
\[
 \sum_{i\in S}\tilde h_\lambda(x_i,\bm{x}^{(i)})
 \le\left(2+\frac{2}{\lambda}\right)\sum_{j\in\mathcal{J}}t_j
 \le\left(2+\frac{2}{\lambda}\right) c(T^*),
\]
and so the proof is complete.
\qed
\end{proof}

\section{Proof of \Cref{thm:intro-efficient}: the polynomial-time algorithm}\label{sec:efficient_algorithm}\label{app:section4}

We now replace the exact offline computation by a deterministic polynomial-time $\rho$-approximation for computing the initial PC-TSP solution. Given the samples $\bm{X}$, a
natural modification is to construct a $\rho$-approximate PC-TSP solution on $\bm{X}$, and make online decisions in the same way as \Cref{alg:exact} of \Cref{sec:exact}. 
However, we cannot apply the same argument to bound the routing/penalty costs of the online requests, as the walk property~\eqref{eq:H} required by \Cref{lem:structural-charges} may now fail due to sub-optimality of the approximation algorithm. Therefore, we define a procedure that \textit{repairs} an arbitrary PC-TSP solution to make the walk property hold, while not increasing the solution's cost.
This is done via the $\Repair$ procedure in \Cref{thm:repair} of \Cref{app:repair}. We next formalize the properties we require of it, which we will then use as a black-box to both design and analyze our polytime algorithm.

\begin{theorem}\label{thm:repair} 
Given an arbitrary request vector $\bm{x}=(x_i)_{i\in[n]}$, an $r$-rooted tour $T$, and a multiplier $\lambda\ge1$, a deterministic polynomial-time procedure $\Repair(\bm{x},T,\lambda)$ returns an $r$-rooted tour $T'$ such that
\begin{props}
    \item $\vis(T)\subseteq \vis(T').$ \label{thm:repair-coverage}
    \item As PC-TSP solutions on $\bm{x}$ with penalties $\lambda \cdot w$, $T'$ is at least as good as $T$:
    \begin{equation}\tag{R}\label{eq:R}
 c(T')+\lambda\sum_{i:\,x_i\notin \vis(T')}w(x_i)
 \le c(T)+\lambda\sum_{i:\,x_i\notin \vis(T)}w(x_i). 
\end{equation} \label{thm:repair-cost}
    \item $\vis(T')$ satisfies the walk property~\eqref{eq:H} for $\bm{x}$ at scale $\lambda$. \label{thm:repair-walk-property}
\end{props}

\end{theorem}

Similar to the exact algorithm in \Cref{sec:exact}, our polytime algorithm will draw
a random $\Lambda \geq 1$ and compute a PC-TSP solution with respect to penalty function $\Lambda \cdot w$ to obtain the claimed guarantee of \Cref{thm:intro-efficient}. However, unlike the exact algorithm, $\Lambda$ is supported on finitely many positive values $(\lambda_j)_{j\in [s]}$ for some integer $s \ge 1$. Moreover, the candidate PC-TSP solutions at scales $\lambda_1, \ldots, \lambda_s$ must be coordinated carefully via $\Repair$ for us to mirror the bound and analysis of the exact algorithm in \Cref{lem:exact-length}. 

We next explain the procedure for an arbitrary choice of $(\lambda_j)_{j\in [s]}$ via the construction of a sequence of anchor maps $(R_{\lambda_j})_{j \in [s]}$ as in \Cref{def:anchor-map}. We will later specify the distribution of $\Lambda$ when we use this procedure to define our polytime algorithm. We emphasize that the below procedure is defined for an arbitrary request vector $\bm{x}$, which need not be the instantiation presented to the online algorithm. This point is critical in the proof of \Cref{lem:approx-charges} below,
whose bound applies to the anchor maps $(R_{\lambda_j})_{j \in [s]}$ constructed.
\paragraph{Generating the PC-TSP solution candidates}
Fix an arbitrary request vector $\bm{x}$. We first construct a $\rho$-approximate PC-TSP
with respect to penalty function $\lambda_1\cdot w$, and denote its tour by $T_0(\bm{x})$.  We then construct tours $T_1(\bm{x}) ,\dots, T_s(\bm{x})$ iteratively using the $\Repair$ procedure as follows:
\begin{equation}\label{eq:family}
 T_j(\bm{x})=\Repair(\bm{x},T_{j-1}(\bm{x}),\lambda_j),\qquad
 R_{\lambda_j}(\bm{x})=\vis(T_j(\bm{x}))\quad(1\le j\le s).
\end{equation}
The given approximation algorithm and $\Repair$ are deterministic by assumption,
so $R_{\lambda_j}(\bm{x})$ and $T_{j}(\bm{x})$ are also deterministic, and defined for \textit{any} request vector $\bm{x} = (x_i)_{i \in [n]}$. Therefore, this procedure generates a sequence of anchor maps $(R_{\lambda_j})_{j\in [s]}$, as in \Cref{def:anchor-map}. We next define the corresponding $\tilde h$-function from~\eqref{eq:h} for each fixed $j$ as below:
\[
 \tilde h_{\lambda_j}(v,\bm{x})=\min\{w(v),2d(v,R_{\lambda_j}(\bm{x}))\} \quad(v\in V),\qquad
 \tilde h_{\lambda_j}(\perp,\bm{x})=0.
\]
By definition of $\Repair$, the anchor map $R_{\lambda_j}$ satisfies the walk property~\eqref{eq:H} at scale $\lambda_j$. Therefore, we can prove the following bound for the $\tilde h$-function that is analogous to \Cref{lem:containment}. 
\begin{lemma}\label{lem:approx-charges}
Fix $j\in\{1,\ldots,s\}$ and an arbitrary request vectors $\bm{x}=(x_i)_{i\in[n]}$ and $\bm{y}=(y_i)_{i\in[n]}$. Let $\bm{x}^{(i)}$ replace coordinate $i$ of $\bm{x}$ by $y_i$. Then
\begin{equation}\label{eq:approx-deterministic-h}
 \sum_{i=1}^n \tilde h_{\lambda_j}(x_i,\bm{x}^{(i)})
 \le\left(2+\frac2{\lambda_j}\right)\TSP(A_1(\bm{x}))
       +\sum_{i:\,x_i\notin A_1(\bm{x})}w(x_i).
\end{equation}
\end{lemma}
\begin{proof}[Proof of \Cref{lem:approx-charges} assuming \Cref{thm:repair}]    
Fix $j,\bm{x},\bm{y}$. The $\Repair$ procedure producing the anchor map $R_{\lambda_j}$ satisfies the walk property~\eqref{eq:H} at scale $\lambda_j$ on every request vector, including each replacement vector $\bm{x}^{(i)}$. Applying \Cref{lem:structural-charges} to $\bm{x},\bm{y}$ with anchor map $R_{\lambda_j}$ and scale $\lambda_j$ gives~\eqref{eq:approx-deterministic-h}.\qed
\end{proof}

We now ready to introduce our actual online algorithm, which is parameterized by $b \ge 1$,
and an integer $s\ge1$. The distribution of $\Lambda$ is then defined as follows:
\begin{equation}\label{eq:approx-scalars} 
 \lambda_j=\frac{bs}{s-j+1}\quad(1\le j\le s),\qquad
 J\sim\Unif\{1,\ldots,s\},\qquad \Lambda=\lambda_J,
\end{equation}
where $J$ is independent of the sample $\bm{X}$ and the actual request arrivals $\bm{Y}$. 
\begin{algorithm}[H]
\caption{Single-sample routing with an approximate offline solution}\label{alg:approx}
\begin{algorithmic}[1]
\Require Simulated requests $\bm{X}$, $b\ge1$, integer $s\ge1$, and a deterministic $\rho$-approximation for offline PC-TSP.
\State Initialize $I\gets\varnothing$.
\State Compute a $\rho$-approximate tour $T_0$ on $\bm{X}$ with penalty function $bw$.
\For{$j=1,\ldots,s$}
 \State $T_j\gets\Repair(\bm{X},T_{j-1},\lambda_j)$, with $\lambda_j$ from~\eqref{eq:approx-scalars}. 
\EndFor
\State Draw $J$ uniformly from $\{1,\ldots,s\}$ independently of $\bm{X},\bm{Y}$; set $\Lambda=\lambda_J$ and $R=\vis(T_J)$.
\For{each nonnull actual request $Y_i=v$, in arrival order}
 \If{$2d(v,R)\le w(v)$}
  \State Accept request $i$, set $I\gets I\cup\{i\}$, and choose a nearest
  location $u\in R$ to $v$; record the round trip $(u,v,u)$.
 \Else
  \State Reject $i$ and pay $w(v)$.
 \EndIf
\EndFor
\For{each accepted request $i\in I$ with $Y_i=v$}
 \State Let $u\in R$ be the nearest location chosen when $i$ was accepted.
 \State Insert the round trip $(u,v,u)$ into $T_J$ at an occurrence of $u$.
\EndFor
\State \Return the accepted request set $I$ and the $r$-rooted tour $T_J$.
\end{algorithmic}
\end{algorithm}
Notice that our online algorithm only executes the $\Repair$ procedure from \eqref{eq:family} on the sample $\bm{X}$. It then uses the randomly chosen tour $T_J$ to serve the actual online requests. Finally, the acceptance rule again uses the original (unscaled) penalties. 
Recalling that $c(T)$ denotes the length of a tour $T$, we have the analogous version
of \Cref{lem:exact-length} from \Cref{sec:exact}, albeit with $\rho$ appearing,
and an inequality in \eqref{eq:average}. 
\begin{lemma}\label{lem:length} 
For the scales in~\eqref{eq:approx-scalars}, 
let $J$ be uniform on $\{1,\ldots,s\}$ and set $\Lambda=\lambda_J$. Then,
\begin{equation}\label{eq:tails}
 \Prb(J\ge j)=\frac b{\lambda_j},\qquad
 \E\!\left[\frac2\Lambda\right]=\frac{1+1/s}{b}.
\end{equation}
Furthermore, for any fixed request vector $\bm{x}=(x_i)_{i\in[n]}$, 
\begin{equation}\label{eq:average}
\begin{aligned}
 \E_J[c(T_J) \mid \bm{X} = \bm{x}]\le\rho\OPT_b(\bm{x}).
\end{aligned}
\end{equation}
\end{lemma}
\begin{proof}[Proof of \Cref{lem:length} assuming \Cref{thm:repair}] 
For the fixed request vector $\bm{x}$,
define the unscaled penalty term $P(R)$ of $R$ as
\begin{equation}\label{eq:LP}
 P(R)=\sum_{i\in[n]:\,x_i\notin R}w(x_i)
 \qquad\text{for }R\subseteq V\cup\{r\}\text{ with }r\in R.
\end{equation}
Since $J$ is uniform on $\{1,\ldots,s\}$ and $\Lambda=\lambda_J$, the definition of $\lambda_j$ in \eqref{eq:approx-scalars} gives
\begin{align*}
 \Prb(J\ge j)&=\frac{s-j+1}{s}=\frac b{\lambda_j},\\
 \E\!\left[\frac2\Lambda\right]
 &=\frac{2}{bs^2}\sum_{k=1}^s k=\frac{1+1/s}{b}.
\end{align*}
Now, for the remainder of the proof, we condition on $\bm{X} = \bm{x}$, and so the only remaining randomness we must consider is over the index $J$. Notice then
that if $T_j$ is the tour constructed by \Cref{alg:approx}, and $T_{j}(\bm{x})$ is the tour defined via $\Repair$ on $\bm{x}$ in \eqref{eq:family}, then these agree.
That is, $T_j=T_j(\bm{x})$ and $R_j=\vis(T_j)$ for $j=0,\ldots,s$. Thus, since we apply $\Repair$ iteratively, the tour $T_j$ is constructed from applying the $\Repair$ procedure on $T_{j-1}$. Therefore, we can utilize~\eqref{eq:R} of \Cref{thm:repair-walk-property} to relate $T_{j-1}$ and $T_j$ with scale $\lambda_j$ as
\[
 c(T_j)+\lambda_j P(R_j)
 \le c(T_{j-1})+\lambda_j P(R_{j-1}),
\]
or equivalently,
\begin{equation}\label{eq:increments}
 c(T_j)-c(T_{j-1})
 \le\lambda_j\bigl(P(R_{j-1})-P(R_j)\bigr).
\end{equation}
Moreover, $P(R_j)$ is nonincreasing in $j$ by \Cref{thm:repair-coverage} of \Cref{thm:repair}. As in \Cref{sec:backbone}, we telescope the tour lengths. For every selected index $J$,
\[
 c(T_J)=c(T_0)+\sum_{j=1}^s
   \bigl(c(T_j)-c(T_{j-1})\bigr)\cdot\one_{\{J\ge j\}}.
\]
Taking expectations and using the tail probabilities,
\begin{align*}
 \E_J[c(T_J) \mid \bm{X} = \bm{x}]
 &=c(T_0)+\sum_{j=1}^s
   \bigl(c(T_j)-c(T_{j-1})\bigr)\cdot\Prb(J\ge j)\\
 &\le c(T_0)+\sum_{j=1}^s
   \lambda_j\bigl(P(R_{j-1})-P(R_j)\bigr)\cdot\frac b{\lambda_j}\\
 &=c(T_0)+b\bigl(P(R_0)-P(R_s)\bigr),
\end{align*}
where the inequality follows from~\eqref{eq:increments}. Finally, $P(R_s)\ge0$ and the $\rho$-approximation guarantee of the offline PC-TSP algorithm give
\[
 c(T_0)+b\bigl(P(R_0)-P(R_s)\bigr)
 \le c(T_0)+bP(R_0)\le\rho\OPT_b(\bm{x}),
\]
proving~\eqref{eq:average}. \qed
\end{proof}

Given \Cref{lem:approx-charges,lem:length}, the remaining competitive analysis
of \Cref{alg:approx} follows the structure of \Cref{sec:exact}.
For each $i\in[n]$, let
\[
 \bm{X}^{(i)}=(X_1,\ldots,X_{i-1},Y_i,X_{i+1},\ldots,X_n)
\]
be the sample with coordinate $i$ replaced by the actual request $Y_i$. The equations \eqref{eq:exact-accounting} in \Cref{prop:basic_upper_bound} and the exchange argument used in \Cref{lem:exchange} apply identically: first fix $j$, exchange $X_i$ and $Y_i$ in the deterministic function $\tilde h_{\lambda_j}$, and then average over the independent $J$ as well. We obtain the counterpart of~\eqref{eq:exact-exchanged}, 
\begin{equation}\label{eq:approx-exchanged}
 \E[\ALG]=\E[c(T_J(\bm{X}))]
       +\E\!\left[\sum_{i=1}^n \tilde h_\Lambda(X_i,\bm{X}^{(i)})\right].
\end{equation}
Notice that the actual tour length $c(T_j(\bm{X}))$ appears in \eqref{eq:approx-exchanged}, rather than $\TSP(\vis(T_j(\bm{X})))$, because the computed tour need not be shortest through its visited locations. The first term is bounded by \Cref{lem:length} and the second term is bounded by \Cref{lem:approx-charges}.
\begin{proof}[Proof of \Cref{thm:intro-efficient} assuming \Cref{thm:repair}]
Let $C=\TSP(A_1(\bm{X}))$ and $P=\sum_{i:X_i\notin A_1(\bm{X})}w(X_i)$ such that $\OPT(\bm{X}) = C+P$. We are comparing the algorithm's performance against $\E[\OPT(\bm{X})] = \E[C] + \E[P]$. We begin by showing that
\begin{equation} \label{eq:approx-target-bound} 
     \E[c(T_J(\bm{X}))] + \E\!\left[\sum_{i=1}^n \tilde h_\Lambda(X_i,\bm{X}^{(i)})\right] \le \left(\rho+2+\frac{1+1/s}{b}\right)\E[C]+(\rho b+1)\E[P].
\end{equation}
where the LHS equals $\E[\ALG]$ by \eqref{eq:approx-exchanged}. We then identify a parameter $b$ that minimizes the larger coefficient of RHS for a given $\rho$ and $s$. That is
\begin{equation}\label{eq:b}
 b=\frac{\rho+1+\sqrt{(\rho+1)^2+4\rho(1+1/s)}}{2\rho}.
\end{equation}
Setting $b$ as above makes both coefficients on the RHS of~\eqref{eq:approx-target-bound} equal to
\begin{equation}\label{eq:finite-factor}
 \alpha_s(\rho)=\frac{\rho+3+\sqrt{(\rho+1)^2+4\rho(1+1/s)}}2.
\end{equation}
which shows that \Cref{alg:approx} is $\alpha_s(\rho)$ competitive for a given $\rho$ and $s$ as $\E[\OPT(\bm{X})] = \E[C] + \E[P]$. 

We bound the two terms in the LHS of \eqref{eq:approx-target-bound} using $\E[C]$ and $\E[P]$, respectively. For the leftmost term of \eqref{eq:approx-target-bound}, apply \Cref{lem:length} to obtain
\begin{equation} \label{eq:approx-restated}
    \E_{J}[c(T_J(\bm{X}))|\bm{X}] \le \rho \OPT_b(\bm{X}) \le \rho \left(\TSP(A_1(\bm{X})) + b \sum_{i \in [n]:\,X_i\notin A_1(\bm{X})}w(X_i)\right)
\end{equation}
where the upper bound of $\OPT_b(\bm{X})$ is from \eqref{eqn:exact_upper_bound}. Taking expectations over $\bm{X}$ in \eqref{eq:approx-restated} gives
\begin{equation} \label{eq:approx-length-term}
\begin{aligned}
    \E[c(T_J(\bm{X}))] &\le \rho\cdot\E[\TSP(A_1(\bm{X}))] + \rho b\cdot\E\!\left[\sum_{i\in[n]:\,X_i\notin A_1(\bm{X})}w(X_i)\right]\\
    &= \rho \cdot \E[C] + \rho b \cdot \E[P]
\end{aligned}
\end{equation}
For the rightmost term, \Cref{lem:approx-charges} applies to every realization of $\bm{X},\bm{Y}, J$, where $\Lambda = \lambda_J$. Therefore,
\[
 \sum_{i=1}^n \tilde h_\Lambda(X_i,\bm{X}^{(i)})
 \le\left(2+\frac2\Lambda\right)\TSP(A_1(\bm{X}))+\sum_{i\in[n]:\,X_i\notin A_1(\bm{X})}w(X_i). 
\]
By taking expectations and using the independence of $J$ from $\bm{X}$ and $\bm{Y}$,
\begin{equation} \label{eq:approx-random-h}
    \begin{aligned}
        \E\!\left[\sum_{i=1}^n \tilde h_\Lambda(X_i,\bm{X}^{(i)})\right] &\le  \E\!\left[\left(2+\frac2\Lambda\right)\TSP(A_1(\bm{X}))\right] + \E\!\left[\sum_{i\in[n]:\,X_i\notin A_1(\bm{X})}w(X_i) \right]\\
        &= \left(2+\frac{1+1/s}{b}\right)\E[C] + \E[P]
    \end{aligned}
\end{equation}
where the last line applies $\E[2/\Lambda]=\frac{1+1/s}{b}$ from \Cref{lem:length}, and the definitions of $C$ and $P$. By combining \eqref{eq:approx-length-term} and \eqref{eq:approx-random-h}, we obtain \eqref{eq:approx-target-bound}. Setting $b$ as in~\eqref{eq:b} sets both coefficients in the RHS of~\eqref{eq:approx-target-bound} to be $\alpha_s(\rho)$ as defined in \eqref{eq:finite-factor}, showing that \Cref{alg:approx} is $\alpha_s(\rho)$ competitive.

This algorithm runs in polynomial time. It executes polynomial-time PC-TSP approximation procedure once, and runs $\Repair$ procedures $s$ times. The repair procedure runs in polynomial time by \Cref{thm:repair}. The online decisions, recorded trips, and final routing also take polynomial time.

To complete the proof of \Cref{thm:intro-efficient}, choose $b$ as in~\eqref{eq:b}. The finite-scale error satisfies
\begin{align*}
 \alpha_s(\rho)-\alpha(\rho)
 &=\frac{\sqrt{\rho^2+6\rho+1+4\rho/s}-\sqrt{\rho^2+6\rho+1}}2\\
 &=\frac{2\rho/s}{\sqrt{\rho^2+6\rho+1+4\rho/s}+\sqrt{\rho^2+6\rho+1}}
 <\frac1s.
\end{align*}
For a given $\eps>0$, take $s=\max\{1,\lceil1/\eps\rceil\}$. Then $1/s\le\eps$ and $s=O(1+1/\eps)$, so \Cref{alg:approx} is a polynomial-time algorithm with competitive ratio at most $\alpha(\rho)+\eps$.
This proves \Cref{thm:intro-efficient}. \qed
\end{proof}


\subsection{Proof of \Cref{thm:repair}}\label{app:repair}\label{sec:repair}
Recall that the $\Repair$ procedure takes an arbitrary request vector $\bm{x}=(x_i)_{i\in[n]}$, an $r$-rooted tour $T$, and a multiplier $\lambda\ge1$ as its input.
Observe that the procedure only needs information about unvisited locations $v \in V \setminus \vis(T)$ and their distances to $\vis(T)$. Moreover, if a walk visits a previously unvisited location, it removes rejection penalties of all requests made from that location. We therefore introduce a residual graph that aggregates all visited locations $\vis(T)$ into a super-node $z$, while aggregating all rejection penalties for unvisited requests by customer locations.

\subsubsection{The residual graph $H_R$}

Let $\pi_{\bm{x}}(v) = \sum_{i\in[n]:\,x_i=v}w(x_i)$ be the aggregated rejection penalties for location $v \in V$. Define $R$ as the set of visited locations and $Q := \{v \in V \setminus R: \pi_{\bm{x}}(v) > 0\}$ be the set of unvisited locations with positive rejection penalties. We form an undirected graph $H_R$ on $\{z\} \cup Q$ with a root $z$. We maintain the edge cost between $u,v \in Q$ as $c_R(u,v):=d(u,v)$, while setting the edge cost between $z$ and $v\in Q$ as $c_R(z,v) := d(v,R)$.

For each $v \in Q$, store its nearest anchor in $R$ as $a_v$ such that $d(v,a_v)=d(v,R)$. 

We abuse notation slightly and identify a walk $W$ on $H_R$ by sequence of edges, $W = (e_1,...,e_\ell)$, in which we denote $c_R(W) := \sum_{j \in [\ell]} c_R(e_j)$ as the sum of its edge costs. Under this edge representation, we say $W$ \textit{visits} a node $v \in \{z\} \cup Q$ if $v$ is incident to an edge $e \in W$. The set $\vis(W)$ denotes the nodes visited by $W$.

A tree is a graph with a unique path between any two nodes, denoted by their edge sets $F$. Its edge costs, $c_R(F)$, is defined similarly as the walk, as $c_R(F) :=  \sum_{e \in F} c_R(e)$. Moreover, we denote $F$ \textit{``visits''} a node if $v$ is incident to an edge $e \in F$, and $\vis(F)$ denotes the nodes visited by $F$.\\

Finally, assign nodes penalties
$$p(z)=0,\qquad p(v)=\frac\lambda2\pi_{\bm{x}}(v)\quad(v\in Q). $$

Given the $r$-rooted tour $T$, one approach to the $\Repair$ algorithm would be as follows. We can construct the residual graph $H_R$ and find a path $\gamma$ that originates in $z$ and visits unvisited locations $V \setminus \vis(T)$ such that the sum of node penalties along the path is at least the path length. Due to the factor $1/2$ in the node penalty, the distance for taking a roundtrip along this path is no greater than the scaled rejection penalties along the path except for the origin. We therefore can double the edges in the path and append it onto $T$ without increasing the total cost. When no such path is found, we can claim that the walk property~\eqref{eq:H} is certified.

Our $\Repair$ algorithm takes a similar approach, except we are looking for a $z$-rooted tree instead of a path. In particular, we use a polynomial-time $\WalkTree$ subroutine that outputs a tree with the following property.

\begin{theorem}[$\WalkTree$ subroutine~\cite{PostSwamy,DFPS}]\label{thm:primitive} 
For a residual graph $H_R$, there exists a deterministic polynomial-time algorithm that returns a $z$-rooted tree $F$ such that, for every path $\gamma$ starting at $z$,
\begin{equation}\label{eq:primitive}
 c_R(F)+\sum_{v\notin \vis(F)}p(v)
 \le c_R(\gamma)+\sum_{v\notin \vis(\gamma)}p(v).
\end{equation}
Note that the root-only path that only consists of $z$ is considered valid. 
\end{theorem}

Post and Swamy~\cite[Theorem~3.2(i)]{PostSwamy} and Dezfuli et al.~\cite[Theorem~3.1]{DFPS} proved the above theorem on a directed graph with arbitrary nonnegative directed costs. IterPCA~\cite[Theorem~3.1]{DFPS} gives a combinatorial implementation that outputs an out-arborescence (directed tree) instead of a tree, with the stronger comparison against collections of rooted walks.

We can use either implementation for $\WalkTree$ subroutine by treating $H_R$ as a directed graph by duplicating all edges and make them bidirectional, except that the root $z$ only has outgoing edges. The output out-arborescence can be treated as a tree by ignoring the directions. Note that all costs and penalties in $H_R$ remain nonnegative, which are required by~\cite{PostSwamy,DFPS}.

We need to relate paths and trees in this residual graph to walks in the original metric. The next two propositions provide those comparisons.

\begin{proposition}[Projecting a walk onto $H_R$]\label{prop:projection} 
	Let $I_0\subseteq\{i\in[n]:x_i\in V\setminus R\}$, and let $\gamma$ be a walk starting in $R$ and visiting $x_i$ for every $i\in I_0$. If $\sum_{i\in I_0}w(x_i)>0$, there is a $z$-rooted path $\widehat\gamma$ in $H_R$ such that
	\[
	c_R(\widehat\gamma)\le c(\gamma),\qquad
	\sum_{v\in \vis(\widehat\gamma)\cap Q}\pi_{\bm{x}}(v)
	\ge\sum_{i\in I_0}w(x_i).
	\]
\end{proposition} 

\begin{proof}
    Discard indices with zero rejection penalty from $I_0$. Let $v_1, \ldots v_k$ be the distinct locations in $Q$ visited by the walk $\gamma$ in the order of first visits. Let $\widehat\gamma=(z,v_1,\ldots,v_k)$ be the path in $H_R$.

    The length of the first segment of $\widehat\gamma$ is bounded above by that of $\gamma$, because if $u \in R$ is the starting location of $\gamma$, then $c_R(z,v_1)=d(v_1,R)\le d(u,v_1)$. The remaining segments of $\widehat\gamma$, $c_R(v_{j-1}, v_j)$ for $j \geq 2$, is also bounded above by the length of walk $\gamma$ between $v_{j-1}$ and $v_j$, as the triangular inequalities ensures that the shortest path from $v_{j-1}$ to $v_j$ is to take edge $(v_{j-1}, v_j)$. Therefore, the length of $\widehat\gamma$ is bounded above by the length of $\gamma$.

    For the second bound, $\pi_{\bm{x}}(v)$ includes the penalties of all indices of $I_0$ at location $v$. Since the path $\widehat\gamma$ visits all locations $x_i$ for $i \in I_0$, this proves the second bound.
\end{proof}

\begin{proposition}[Lifting an auxiliary tree]\label{prop:lifting} 
	Let $F$ be a $z$-rooted tree in $H_R$, and put $S=\vis(F)\setminus\{z\}$. There is an $r$-rooted tour $T'$ with visited set $R\cup S$ and length
	\[
	c(T')=c(T)+2c_R(F).
	\]
	It can be constructed by inserting tours rooted at locations in $R$ into $T$.
\end{proposition} 
\begin{proof}
    Delete $z$ from the tree $F$. Every remaining connected component has exactly one deleted edge to $z$, as otherwise, $F$ is disconnected or $F$ has a cycle. 
    For every deleted edge $(z,v)$, replace it with $(a_v, v)$ where $a_v \in \vis(T)$ is the nearest anchor from $v$. The new component is a tree rooted at one of the nodes in $\vis(T)$. Since $(z,v)$ and $(a_v, v)$ have the same costs, the sum of the edge costs of all new components equals $c_R(F)$.

    For each component that is rooted in $a_v$, traverse each edge once in each direction. This gives a tour starting and ending at $a_v$ of twice the branch cost. Insert it at an occurrence of $a_v$ on $T$. Repeat for all components, where branches with a common attachment anchor can be inserted consecutively. Since the resulting tour $T'$ consists of the original tour $T$ and the inserted subtour of total length $2c_R(F)$, this proves the identity.
\end{proof}

\subsubsection{The complete procedure and its analysis}
We now introduce the $\Repair$ procedure. Let $\WalkTree(H_R, z)$ be the subroutine introduced in \Cref{thm:primitive}, taking residual graph $H_R$ and root $z$ as input and outputs a tree with properties defined in \Cref{thm:primitive}.
All choices, including nearest anchors and traversal orders, use fixed deterministic tie-breaking.

\begin{algorithm}[H]
	\caption{$\Repair(\bm{x},T,\lambda)$}\label{alg:repair}
	\begin{algorithmic}[1]
		\Require Request vector $\bm{x}$, $r$-rooted tour $T$, multiplier $\lambda\ge1$.
		\State Compute $\pi_{\bm{x}}(v)=\sum_{i:x_i=v}w(x_i)$; set $R\gets \vis(T)$ and $T' \gets T$.
		\Loop
		\State $Q\gets\{v\in V\setminus R:\pi_{\bm{x}}(v)>0\}$.
		\If{$Q=\varnothing$} \State \Return the tour $T'$. \EndIf 
		\State Build $H_R$ and record the nearest anchors $a_v$ for all $v \in Q$.
		\State $F\gets\WalkTree(H_R, z)$; $S\gets \vis(F)\setminus\{z\}$.
		\If{$S=\varnothing$} \State \Return the tour $T'$. \EndIf
		\State Insert the tours obtained by doubling the branches of $F$ into $T'$ as in \Cref{prop:lifting}. 
		\State $R\gets R\cup S$.
		\EndLoop
	\end{algorithmic}
\end{algorithm}

\begin{proof}[Proof of \Cref{thm:repair}]
Every successful iteration inserts tours at locations of the current tour. 
Thus the procedure returns $T'$ with $\vis(T)\subseteq \vis(T')$, satisfying \Cref{thm:repair-coverage}. We show that \Cref{alg:repair} satisfies \Cref{thm:repair-cost} and \Cref{thm:repair-walk-property}, and that its running time is polynomial.

We first show that \Cref{thm:repair-cost} holds. Denote $p(B) := \sum_{v\in B} p(v)$. In one iteration, put $S=\vis(F)\setminus\{z\}$. Applying \Cref{thm:primitive} on
the output  with the root-only path gives
\[
 c_R(F)+p(Q\setminus S)\le p(Q).
\]
Canceling the penalties outside $S$ yields $c_R(F) \le p(S) = \frac{\lambda}{2}\sum_{v\in S}\pi_{\bm{x}}(v)$ and
\begin{equation}\label{eq:affordable}
 2c_R(F)\le\lambda\sum_{v\in S}\pi_{\bm{x}}(v).
\end{equation}
If $S\ne\varnothing$, the procedure constructs a new tour by converting $F$ into tours of total length $2c_R(F)$ attached to the current tour, as defined in \Cref{prop:lifting}. By doing so, the scaled rejection penalties on nodes in $S$, $\lambda\sum_{v\in S}\pi_{\bm{x}}(v)$, are no longer incurred, as they are visited by the new tour. The change of total cost from the old tour to the new tour is $2c_R(F) - \lambda\sum_{v\in S}\pi_{\bm{x}}(v)$, which is always nonpositive by~\eqref{eq:affordable} for every iteration. Therefore, \Cref{alg:repair} satisfies~\eqref{eq:R} and \Cref{thm:repair-cost} holds.

Next, we verify \Cref{thm:repair-walk-property} by ensuring that the resulting tour $T'$ satisfies the walk property \eqref{eq:H}. If the procedure stops with $Q=\varnothing$, every omitted request has penalty zero, and~\eqref{eq:H} follows. Otherwise, the procedure stops with $S = \varnothing$, meaning $\WalkTree$ has returned the root-only tree. Applying \Cref{thm:primitive} on every rooted residual path $\widehat\gamma$ gives
\[
 p(Q)\le c_R(\widehat\gamma)+p(Q\setminus \vis(\widehat\gamma)),
 \qquad p(Q\cap \vis(\widehat\gamma))\le c_R(\widehat\gamma).
\]

Consider any walk $\gamma$ from a final anchor through a subset of omitted request indices $I_0$. If their total penalty is zero, the walk property is immediate. Otherwise \Cref{prop:projection} 
supplies a residual path $\widehat\gamma$ of length $c_R(\widehat\gamma)$ 
at most $c(\gamma)$ with its aggregate penalty at least $\sum_{i\in I_0}w(x_i)$. Scaling the penalties by $\frac{\lambda}{2}$ gives
$$ p(Q\cap \vis(\widehat\gamma)) = \frac{\lambda}{2}\sum_{v\in \vis(\widehat\gamma) \cap Q}\pi_{\bm{x}}(v) \ge\frac{\lambda}{2}\sum_{i\in I_0}w(x_i).$$ 
Combining the inequalities gives
\[
 \frac\lambda2\sum_{i\in I_0}w(x_i)
 \le p(Q\cap \vis(\widehat\gamma))
 \le c_R(\widehat\gamma)\le c(\gamma)
\]
and $\lambda\sum_{i\in I_0}w(x_i) \le 2 c(\gamma)$, certifying the walk property \eqref{eq:H} and \Cref{thm:repair-walk-property}.

Lastly, we show that the procedure runs in polynomial time, and the output has the polynomial representation. Let $N$ be the number of initially unvisited
customer locations with positive aggregate penalty. At each iteration of the procedure, $\WalkTree$ finds a tree in polynomial time. Moreover, each residual graph has at most $N+1$ nodes and $O(N^2)$ directed edges. Thus, resulting tree $F$ has at most $N$ edges adding at most $2N$ traversals to the original tour. This means each iteration runs in polynomial time and adds a polynomial number of edge traversals to the tour.

Each non-terminating iteration
adds at least one location permanently, so there are at most $N$ iterations
and at most one further iteration that terminates the procedure. Since the number of iterations is also polynomial in $N$, the running time of the whole procedure is polynomial.
\qed

\end{proof}

\section{Tightness and lower bounds}\label{app:lower}
We distinguish two statements. The $2+\sqrt2$ guarantee of \Cref{alg:exact} is tight for the exact random-scale policy at its prescribed base multiplier. A different construction proves \Cref{thm:lower}, which applies to every online algorithm, even with full knowledge of the distributions.

\subsection{Tightness for \Cref{alg:exact}}
\begin{proposition}\label{prop:exact-tight}
	For \Cref{alg:exact} with base $b\ge1$, the competitive ratio is at least $b+1$. At $b=1+\sqrt2$, it equals $2+\sqrt2$.
\end{proposition}
\begin{proof}
	There is one nondepot location $v$ with $d(r,v)=1/2$ and one deterministic request there, of penalty $\delta\in(0,1/b)$. The sample and actual request are identical. The unscaled optimum rejects at cost $\delta$, rather than paying one to visit $v$.
	
	The scale-$\Lambda$ sample optimum visits $v$ exactly when $\Lambda\delta\ge1$, apart from a probability-zero tie. This event has probability $b\delta$. On it, $v$ is an anchor, the actual request is accepted, and its final tour costs one. Otherwise the only anchor is $r$, the actual request is rejected, and the cost is $\delta$. Thus
	\[
	\frac{\E[\ALG]}{\E[\OPT(\bm{Y})]}
	=\frac{b\delta+(1-b\delta)\delta}{\delta}
	=b+1-b\delta.
	\]
	Let positive rational $\delta$ tend to zero. For $b=1+\sqrt2$, \Cref{thm:intro-exact} gives the matching upper bound. The accepted request already has the shortest possible route, so final shortcutting cannot reduce this loss.\qed
\end{proof}

This example concerns the actual policy, not merely the upper bound that pays for its entire sample tour. It does not establish an optimal ratio for the problem: always rejecting is optimal on the instance. Nor does it rule out other scale distributions, bases, or selection rules. The next construction instead gives a lower bound for every online algorithm.

\subsection{A lower bound for every online algorithm}
The algorithm may know every distribution, use unlimited computation, receive independent samples, and adapt to the full actual history. The construction balances each rejection penalty against the remaining online value before any acceptance. A prophet can instead decide whether a given tour is worthwhile after seeing all requests.

\paragraph{The finite construction.}
Fix $n\ge2$ and a positive rational $\delta$. Put the depot at zero and location $v_i$ at
\[
v_i=\frac12+\frac{i-1}{n}\delta\qquad(1\le i\le n),
\]
with ordinary line distances. Any tour serving at least one request costs at least one. A tour serving all realized requests costs at most $1+2\delta$. Set
\begin{equation}\label{eq:lb-instance}
	w(v_i)=\frac in,\qquad
	Y_i=\begin{cases}
		v_i,&\text{with probability }1/i,\\
		\perp,&\text{with probability }1-1/i.
	\end{cases}
\end{equation}
The requests are independent and are revealed in epochs $1,\ldots,n$. Each location can be requested at most once. Write
\[
B_i=\one_{\{Y_i=v_i\}},\qquad
S_n=\sum_{i=1}^n\frac in B_i,\qquad
a_n=\E[\min\{S_n,1\}].
\]
The first request is deterministic, and the expected cost of rejecting every request is $\E[S_n]=\sum_i(i/n)(1/i)=1$.

\begin{lemma}\label{lem:lb-online}
	The optimal expected online cost in~\eqref{eq:lb-instance} is exactly one, even with full distributional knowledge and independent auxiliary samples. The prophet benchmark satisfies
	\begin{equation}\label{eq:lb-sandwich}
		a_n\le\E[\OPT(\bm{Y})]\le a_n+2\delta.
	\end{equation}
\end{lemma}
\begin{proof}
Set $v_0=0$. After the first $t$ epochs, let $Q_t$ be the index of the farthest accepted location, with $Q_t=0$ if nothing has been accepted. Since $v_1<\cdots<v_n$, this is also the last accepted request index. The shortest tour visiting all accepted locations has length $2v_{Q_t}$.

For $0\le q\le t\le n$, let $J_t(q)$ be the minimum expected sum of future rejection penalties and further increases in the required tour length, starting after epoch $t$ with $Q_t=q$. Past rejection penalties and the required length $2v_q$ are excluded from $J_t(q)$. The length increases telescope to the final tour length, so $J_0(0)$ is the optimal expected online cost. Earlier rejection payments remain sunk even if the final tour visits their locations.

With the distributions known, $(t,q)$ is a sufficient state: it determines the required tour length, and future requests are independent of the entire past. Independent auxiliary samples do not change those future laws. Randomizing among actions cannot improve on the minimum of their conditional continuation costs.

The terminal values are $J_n(q)=0$ for $0\le q\le n$. For $0\le q\le t<n$, put $i=t+1$. With probability $1-1/i$ no request appears, and the next state is $(t+1,q)$. If request $i$ appears, rejection costs $i/n$ and retains $q$; acceptance increases the required tour length by $2(v_i-v_q)$ and changes the state to $i$. Thus the exact Bellman equation is
\begin{equation}\label{eq:lb-bellman}
\begin{split}
 J_t(q)={}&\left(1-\frac1i\right)J_{t+1}(q)\\
 &+\frac1i\min\left\{\frac in+J_{t+1}(q),\,
                   2(v_i-v_q)+J_{t+1}(i)\right\}.
\end{split}
\end{equation}
We claim that $J_t(0)=(n-t)/n$ for every $t\in\{0,\ldots,n\}$. We prove this by backward induction, starting from $J_n(0)=0$. Suppose the claim holds at $t+1$, and put $i=t+1$. At $q=0$, the rejection alternative in~\eqref{eq:lb-bellman} equals
\[
 \frac in+J_{t+1}(0)=\frac in+\frac{n-i}{n}=1,
\]
whereas the acceptance alternative satisfies
\[
 2v_i+J_{t+1}(i)\ge2v_i\ge1,
\]
since all future penalties and tour-length increases are nonnegative. The minimum in~\eqref{eq:lb-bellman} is therefore one, giving
\[
 J_t(0)=\left(1-\frac1i\right)\frac{n-i}{n}+\frac1i
        =\frac{n-t}{n}.
\]
This completes the induction. In particular, $J_0(0)=1$, proving the online bound.

It remains to bound the prophet value. Rejecting all requests costs $S_n$, whereas serving all realized requests costs at most $1+2\delta$. For the lower bound, any solution either rejects all requests and pays $S_n$, or serves at least one request and has tour length at least one. Thus, for every realization of $\bm{Y}$,
\[
 \min\{S_n,1\}\le\OPT(\bm{Y})\le\min\{S_n,1+2\delta\}
                          \le\min\{S_n,1\}+2\delta.
\]
Taking expectations proves~\eqref{eq:lb-sandwich}.\qed
\end{proof}

\subsection{The asymptotic constant}
We use the following limit theorem.
\begin{lemma}[Dickman limit~\cite{Pinsky18}]\label{lem:dickman}
	Let the $B_i$ be independent Bernoulli variables with means $1/i$. Then $n^{-1}\sum_{i=1}^n iB_i$ converges in distribution to a nonnegative random variable $D$ whose density on $[0,1]$ is $e^{-\gamma_{\mathrm E}}$. Here $\gamma_{\mathrm E}$ is the Euler--Mascheroni constant.
\end{lemma}
The convergence and density normalization are recorded in Pinsky~\cite[Section~1]{Pinsky18}. Applying \Cref{lem:dickman} to the bounded continuous function $u\mapsto\max\{0,\min\{u,1\}\}$ gives
\begin{align*}
 a_n&\longrightarrow\E[\min\{D,1\}]\\
 &=1-\int_0^1(1-u)e^{-\gamma_{\mathrm E}}\,du
 =1-\frac12e^{-\gamma_{\mathrm E}},
\end{align*}
where the last line uses the stated density of $D$ on $[0,1]$.

\begin{proof}[Proof of \Cref{thm:lower}]
Fix $\alpha<(1-\frac12e^{-\gamma_{\mathrm E}})^{-1}$. For $\alpha\le0$, any instance with positive optimal cost suffices, so assume $\alpha>0$. The preceding limit gives
\[
 \lim_{n\to\infty}a_n=1-\frac12e^{-\gamma_{\mathrm E}}<\frac{1}{\alpha}.
\]
Choose a finite $n\ge2$ with $a_n<1/\alpha$, and then choose a positive rational $\delta$ such that $a_n+2\delta<1/\alpha$. For the instance~\eqref{eq:lb-instance} with these parameters, \Cref{lem:lb-online} gives, for every online algorithm,
\begin{equation}\label{eq:lb-finite-ratio}
 \alpha\E[\OPT(\bm{Y})]\le \alpha(a_n+2\delta)<1\le\E[\ALG].
\end{equation}
Thus no online algorithm is $\alpha$-competitive on this finite line-metric instance, even with full distributional knowledge, proving the theorem.\qed
\end{proof}

\label{main-end}
\clearpage

\section*{Funding Acknowledgments}
The authors' work was partially funded by the U.S.\ Air Force Office of Scientific Research, FA9550-25-1-0341.

\section*{AI Acknowledgments}
We used ChatGPT (OpenAI; GPT-5.6 and GPT-6) to assist with developing and checking proof arguments and with drafting and revising the manuscript. In particular, ChatGPT found the construction establishing the lower bound of \Cref{thm:lower}. It also identified IterPCA as a way to implement the repair procedure of \Cref{thm:repair} after we had formalized the desired walk guarantee of \Cref{def:H}. The authors take full responsibility for the correctness of the results and the final content of the paper.

\bibliographystyle{acm}
\bibliography{tsp_ref_arXiv}

\clearpage
\appendix
\crefalias{section}{appendix}

\section{Additions to \Cref{sec:exact}}

\subsection{Proof of \Cref{prop:basic_upper_bound}} \label{pf:prop:basic_upper_bound}
    Let $T$ be the final tour computed by the algorithm.
    The tour $T$ consists of the initial tour on $A_\Lambda(\bm{X})$,
    as well as any round trips to accepted requests $i \in [n]$
    with $Y_i \notin A_\Lambda(\bm{X})$. Thus, the length of $T$, denoted $c(T)$, is
    \begin{equation}
        c(T) = \TSP(A_\Lambda(\bm{X})) + \sum_{\substack{i\in I: \\ Y_i \notin A_\Lambda(\bm{X})}} 2 d(Y_i, A_\Lambda(\bm{X})),
    \end{equation}
    where $I \subseteq [n]$ is the set of accepted requests.
    The total cost of the algorithm, denoted $\ALG$, is then:
    \begin{equation} \label{eq:initial-alg-bound}
        \ALG = \TSP(A_\Lambda(\bm{X})) + \sum_{\substack{i\in I: \\ Y_i \notin A_\Lambda(\bm{X})}} 2 d(Y_i, A_\Lambda(\bm{X})) + \sum_{i \in[n]: i \notin I} w(Y_i).
    \end{equation}
    For every nonnull request $Y_i = v \notin A_\Lambda(\bm{X})$, the algorithm adds a round trip of total length $2d(v, A_\Lambda(\bm{X}))$ if $2d(v, A_\Lambda(\bm{X})) \le w(v)$, and pays the penalty $w(v)$ otherwise. Therefore, \eqref{eq:initial-alg-bound} can be simplified to
    \begin{equation} \label{eq:initial-alg-bound-h}
        \ALG = \TSP(A_\Lambda(\bm{X})) + \sum_{i: Y_i \notin A_\Lambda(\bm{X})} h_\Lambda(Y_i, \bm{X})
    \end{equation}
    Null requests have $h_\Lambda(\perp,\bm{X})=0$. If $Y_i \in A_\Lambda(\bm{X})$, $h_\Lambda(Y_i, \bm{X})$ evaluates to zero as $d(Y_i, A_\Lambda(\bm{X})) = 0$. Hence, we can extend the summation of the rightmost term of \eqref{eq:initial-alg-bound-h} to apply to all $i\in[n]$ and hence complete the proof. \qed

\subsection{Proof of \Cref{lem:exchange}} \label{pf:lem:exchange}
Fix $i$ and condition on all other sample coordinates. The sample $X_i$ and actual request $Y_i$ remain independent draws from $D_i$. Swapping them leaves their joint distribution unchanged and exchanges $h_\lambda(Y_i,\bm{X})$ with $h_\lambda(X_i,\bm{X}^{(i)})$. Hence
\begin{equation}\label{eq:basic-exchange-equation}
 \E[h_\lambda(Y_i,\bm{X})\mid (X_k)_{k\ne i}]
 =\E[h_\lambda(X_i,\bm{X}^{(i)})\mid (X_k)_{k\ne i}].
\end{equation}
Let $\bm{z}=(z_k)_{k\ne i}$ be an arbitrary instantiation of the other coordinates, i.e., $(X_k)_{k\ne i}$. Averaging the conditional expectations gives
\begin{equation}\label{eq:exchange-conditional-1}
\begin{aligned}
 \E[h_\lambda(Y_i,\bm{X})]
 &=\sum_{\bm{z}}\E[h_\lambda(Y_i,\bm{X})\mid (X_k)_{k\ne i}=\bm{z}] \cdot\Prb[(X_k)_{k\ne i}=\bm{z}],
\end{aligned}
\end{equation}
and similarly
\begin{equation}\label{eq:exchange-conditional-2}
\begin{aligned}
 \E[h_\lambda(X_i,\bm{X}^{(i)})]
 &=\sum_{\bm{z}}\E[h_\lambda(X_i,\bm{X}^{(i)})\mid (X_k)_{k\ne i}=\bm{z}] \cdot\Prb[(X_k)_{k\ne i}=\bm{z}].
\end{aligned}
\end{equation}
The conditional expectations in the two sums agree by~\eqref{eq:basic-exchange-equation}. This proves the lemma.\qed

\subsection{Proof of \Cref{lem:containment} assuming \Cref{lem:structural-charges}} \label{pf:lem:containment}
Fix $\lambda\ge1$. We first check that $A_\lambda$ satisfies the walk
property~\eqref{eq:H} on every input. Given a request vector $\bm{x}$,
let $T$ be the optimal tour with penalty function $\lambda w$ used to
define $A_\lambda(\bm{x})$, and let $\gamma$ start in
$A_\lambda(\bm{x})$ and visit $x_i$ for every omitted request index
$i\in I_0$. Inserting $\gamma$ followed by its reverse into $T$ adds
length $2c(\gamma)$ and allows us to serve every request in $I_0$,
saving at least $\lambda\sum_{i\in I_0}w(x_i)$ in penalties. If
\eqref{eq:H} failed, this would give a strictly cheaper PC-TSP solution
with penalty function $\lambda w$, contradicting the optimality of $T$.

Apply \Cref{lem:structural-charges} with $R_\lambda=A_\lambda$.
Since $\tilde h_\lambda=h_\lambda$ in this case, the conclusion of
\Cref{lem:structural-charges} is exactly~\eqref{eq:containment} of
\Cref{lem:containment}.\qed

\section{Random penalties and Poisson arrivals}\label{app:arrivals}
We define two extensions of the model in the preliminaries and prove that the
information-theoretic guarantee of \Cref{thm:intro-exact} holds in each.
Throughout, the finite metric space $(V\cup\{r\},d)$, the depot $r\notin V$,
and the definitions of a tour and its length are unchanged. We describe the
modifications to \Cref{alg:exact}; we do not consider the polynomial-time
implementation in this section.

\subsection{Random request-dependent penalties}\label{app:random-penalties}
\paragraph{The offline problem.}
In this extension, a request specifies both its location and its rejection
penalty, rather than obtaining its penalty from a fixed function $w$.
A request vector is $\bm{x}=((v_i,p_i))_{i\in[n]}$, where $v_i\in V$ and
$p_i\ge0$, or $(v_i,p_i)=(\perp,0)$ for a null request. All penalties are
finite, but they need not be bounded by a common constant. As before, a
solution consists of an accepted request set $I\subseteq[n]$ containing no
null requests and an $r$-rooted tour $T$ that visits $v_i$ for each $i\in I$.
Its cost is
\[
 c(T)+\sum_{i\in[n]\setminus I}p_i.
\]
Several requests may have the same location and different penalties. A visit
can serve all of them, but a penalty already paid for rejecting a request
is not refunded if the final tour visits its location.

For a fixed request vector $\bm{x}$, define the unscaled penalty term
\[
 P(R)=\sum_{i\in[n]:\,v_i\notin R}p_i
 \qquad(R\subseteq V\cup\{r\},\ r\in R).
\]
We extend the notation $\OPT_\lambda(\bm{x})$ to mean the minimum cost when
each request penalty is multiplied by $\lambda\ge1$, and set
$\OPT(\bm{x})=\OPT_1(\bm{x})$. Thus,
\begin{equation}\label{eq:random-penalty-opt}
 \OPT_\lambda(\bm{x})
 =\min_{R\subseteq V\cup\{r\}:\,r\in R}
   \bigl\{\TSP(R)+\lambda P(R)\bigr\}.
\end{equation}
Indeed, once the visited locations are fixed, accepting every nonnull request
there can only reduce the cost. Let $A_\lambda(\bm{x})$ be the set of locations
visited by an optimal tour for these scaled penalties, including $r$, with
an arbitrary fixed deterministic tie-breaking rule. The offline computation
can equivalently use the aggregate location penalties
$\pi_{\bm{x}}(v)=\sum_{i:\,v_i=v}p_i$.

\paragraph{The online problem and the sample.}
There are $n$ epochs. The requests $Y_1,\ldots,Y_n$ are independent, with
$Y_i$ drawn from a distribution $D_i$ supported on
$(V\times\mathbb{R}_{\ge0})\cup\{(\perp,0)\}$.
The distributions may differ across epochs, and the location and penalty
within a request may be dependent. The algorithm knows the metric and $n$,
but not the distributions. Before the actual requests arrive, it receives
$\bm{X}=(X_1,\ldots,X_n)$, where the $X_i$ are independent, $X_i$ has law
$D_i$, and $\bm{X}$ is independent of $\bm{Y}=(Y_1,\ldots,Y_n)$.
Thus each sample contains both components of a request, not independently
sampled location and penalty components.

At epoch $i$, the algorithm observes the entire pair $Y_i$. It must reject
a null request, at zero cost. Otherwise, on observing $Y_i=(v,p)$, it must
irrevocably accept the request or reject it and pay $p$. After all epochs,
it returns the accepted request set and an $r$-rooted tour through their
locations. Its cost $\ALG$ is the cost defined above on the actual vector
$\bm{Y}$. The benchmark is $\E[\OPT(\bm{Y})]$, and competitiveness is defined
by the same inequality as in the preliminaries.

\paragraph{The algorithm.}
Draw $U$ uniformly from $(0,1)$, independently of the sample and actual
requests, and set $\Lambda=b/U$ with $b=1+\sqrt2$. Compute an optimal
sample tour $T$ with every sampled request penalty multiplied by $\Lambda$,
and record its visited locations $A_\Lambda(\bm{X})$.
For an actual nonnull request $Y_i=(v,p)$, accept precisely when
\[
 2d(v,A_\Lambda(\bm{X}))\le p.
\]
On acceptance, add $i$ to $I$ and record $(u,v,u)$, where
$u\in A_\Lambda(\bm{X})$ is a nearest sampled-tour location to $v$.
On rejection, pay $p$. The anchor set remains fixed throughout the online
phase. After the final epoch, insert each recorded round trip into $T$ at
its recorded location $u$ and return $I$ and $T$, exactly as in
\Cref{alg:exact}. In particular, scaling applies to the sample computation,
not to the actual rejection penalties.

\begin{proposition}\label{prop:random-penalties-exact}
The preceding algorithm is $(2+\sqrt2)$-competitive for the model with
random request-dependent penalties, using one sample from each request
distribution and one exact offline PC-TSP computation.
\end{proposition}
\begin{proof}
For a fixed multiplier $\lambda\ge1$, extend the exact algorithm's
$h$-function to pair-valued requests by
\begin{equation}\label{eq:random-penalty-h}
 \begin{aligned}
  h_\lambda((v,p),\bm{x})
  &=\min\{p,2d(v,A_\lambda(\bm{x}))\}\quad(v\in V),\\
  h_\lambda((\perp,0),\bm{x})&=0.
 \end{aligned}
\end{equation}
The tour construction and acceptance rule give the same accounting identity
as in \Cref{prop:basic_upper_bound}:
\[
 \ALG=\TSP(A_\Lambda(\bm{X}))
       +\sum_{i=1}^n h_\Lambda(Y_i,\bm{X}).
\]
Let $\bm{X}^{(i)}$ be $\bm{X}$ with the entire pair $X_i$ replaced by $Y_i$.
Conditional on all other sample coordinates, $X_i$ and $Y_i$ are independent
with the same law $D_i$. Exchanging these two pairs therefore gives
\[
 \E[h_\lambda(Y_i,\bm{X})]
 =\E[h_\lambda(X_i,\bm{X}^{(i)})].
\]
After averaging over the independent multiplier, we obtain
\begin{equation}\label{eq:random-penalty-exchanged}
 \E[\ALG]
 =\E[\TSP(A_\Lambda(\bm{X}))]
  +\E\!\left[\sum_{i=1}^n h_\Lambda(X_i,\bm{X}^{(i)})\right].
\end{equation}

We next justify the two deterministic estimates used in \Cref{sec:exact}.
For each fixed $\bm{x}$, \eqref{eq:random-penalty-opt} is the minimum of
finitely many affine functions of $\lambda$, with nonnegative unscaled
penalties $P(R)$. This is precisely the representation used in
\Cref{sec:backbone}, and its proof gives
\begin{equation}\label{eq:random-penalty-length}
 \E_\Lambda[\TSP(A_\Lambda(\bm{x}))]=\OPT_b(\bm{x}).
\end{equation}
In particular, the proof does not require that different requests at the
same location have the same penalty.

The walk-property argument also holds with these request penalties.
For any fixed $\bm{x}$, if a walk $\gamma$ starts in
$A_\lambda(\bm{x})$ and visits $v_i$ for all omitted request indices
$i\in I_0$, optimality gives
\[
 \lambda\sum_{i\in I_0}p_i\le2 c(\gamma).
\]
Otherwise, inserting $\gamma$ and its reverse into the optimal scaled tour
and accepting those requests would strictly reduce its objective.
This property holds on every pair-valued replacement input. Moreover,
replacing coordinate $j$ preserves both the location and the penalty of
every other request $k\ne j$. Hence the tour-segment proof of
\Cref{lem:structural-charges} applies to the locations $v_k$, with $p_k$
in place of $w(x_k)$:
the interior penalty sum is bounded by $2/\lambda$ times the segment
length, the starting $h$-term by twice that length, and each interior
$h$-term by its own penalty $p_k$. Chaining the segments and bounding
requests outside the unscaled optimal tour by their penalties gives,
for any pair-valued vectors $\bm{x},\bm{y}$ and their replacements,
\begin{equation}\label{eq:random-penalty-h-bound}
 \sum_{i=1}^n h_\lambda(x_i,\bm{x}^{(i)})
 \le\left(2+\frac2\lambda\right)\TSP(A_1(\bm{x}))
     +P(A_1(\bm{x})).
\end{equation}

Let $C=\TSP(A_1(\bm{X}))$ and let $P$ be the unscaled rejection penalty
of this sample optimum, so $C+P=\OPT(\bm{X})$.
By \eqref{eq:random-penalty-length} and the feasibility of the unscaled
optimum with penalties multiplied by $b$,
\[
 \E[\TSP(A_\Lambda(\bm{X}))]
 =\E[\OPT_b(\bm{X})]\le\E[C]+b\E[P].
\]
Applying \eqref{eq:random-penalty-h-bound} to each realization and using
the independence of $\Lambda$, together with $\E[2/\Lambda]=1/b$, gives
\[
 \E\!\left[\sum_{i=1}^n h_\Lambda(X_i,\bm{X}^{(i)})\right]
 \le\left(2+\frac1b\right)\E[C]+\E[P].
\]
Substitution into \eqref{eq:random-penalty-exchanged} yields
\[
 \begin{aligned}
  \E[\ALG]
  &\le\left(3+\frac1b\right)\E[C]+(b+1)\E[P]\\
  &=(2+\sqrt2)\E[\OPT(\bm{Y})],
 \end{aligned}
\]
since $b=1+\sqrt2$ and $\bm{X},\bm{Y}$ have the same distribution.

These expectations are finite even when the request penalties do not have
finite means. Every scaled optimum, and thus its tour length and its
unscaled rejection penalty, is bounded by $\TSP(V\cup\{r\})$.
Also, $h_\lambda((v,p),\bm{x})\le2d(v,r)$ because every anchor set
contains $r$. Consequently,
$\ALG\le\TSP(V\cup\{r\})+2n\max_{v\in V}d(v,r)$
when $V\ne\varnothing$; the case $V=\varnothing$ has zero cost.\qed
\end{proof}

\subsection{Finite-intensity Poisson arrivals}\label{app:poisson}
\paragraph{The arrival model.}
Here we retain the fixed penalty function $w:V\to\mathbb{R}_{\ge0}$ from
the preliminaries, but replace the fixed number of epochs by arrivals over
a known time horizon $[0,1]$. Any fixed finite horizon can be rescaled to
this interval. For each location $v\in V$, requests arrive according to an
inhomogeneous Poisson process with a deterministic nonnegative integrable
intensity function $\nu_v(t)$. The processes at different locations are
independent. Specifically, the number of requests at $v$ in $(a,b]$ is
Poisson with mean $\int_a^b\nu_v(t)\,dt$, and counts on disjoint time
intervals are independent. Write
\[
 \mu_v=\int_0^1\nu_v(t)\,dt,
 \qquad m=\sum_{v\in V}\mu_v<\infty.
\]
At every arrival, the algorithm observes its time and location $v$ and must
immediately accept or reject the request; rejection incurs $w(v)$.
The total number of arrivals is not known in advance. There are no null
placeholders in the arrival stream, and a location may be requested
several times. After time $1$, the algorithm returns the accepted request
indices $I$ and an $r$-rooted tour visiting their locations. If
$\bm{Y}=(Y_1,\ldots,Y_M)$ lists the actual request locations in chronological
order, its cost is
\[
 \ALG=c(T)+\sum_{i\in[M]\setminus I}w(Y_i).
\]
The offline benchmark is $\E[\OPT(\bm{Y})]$, with the same finite-vector
definition as in the preliminaries on every realization. In particular,
arrival times impose no travel deadlines: both the algorithm and the
prophet construct their tours after the arrival horizon.

\paragraph{The sample and the algorithm.}
The algorithm knows the metric, $w$, and the horizon, but not the intensity
functions or their integrals. Before time $0$, it receives one independent
realization of all the location processes over the same horizon, with the
same intensity functions. Let $N_v$ be the sampled number of arrivals at
$v$, and let $M_v$ be its actual number. Each of $N_v,M_v$ is Poisson
with mean $\mu_v$; these counts are independent across locations and
between the sampled and actual realizations. Consequently,
\[
 N=\sum_{v\in V}N_v,\qquad M=\sum_{v\in V}M_v,
 \qquad N,M\sim\operatorname{Poisson}(m),
\]
where $N$ and $M$ are independent. Let $\bm{X}=(X_1,\ldots,X_N)$ list the
sampled request locations, retaining one entry per event, including repeated
locations. Thus one sample means a realization of the entire collection
of processes, not one request per location. The sample and actual counts
need not agree.

Use \Cref{alg:exact} on this sample: independently draw
$\Lambda=b/U$, with $b=1+\sqrt2$ and $U$ uniform on $(0,1)$, and compute
an exact sample tour with scaled aggregate penalty
$\Lambda N_vw(v)$ at location $v$. Its visited locations are
$A_\Lambda(\bm{X})$. For an actual arrival at $v$, accept if and only if
$2d(v,A_\Lambda(\bm{X}))\le w(v)$, recording a round trip from a nearest
location in $A_\Lambda(\bm{X})$; otherwise pay $w(v)$. After time $1$,
insert all recorded round trips into the sample tour and return that tour
and the accepted request indices. When the sample is empty, the sample
tour is $(r)$ and its anchor set is $\{r\}$. The algorithm requires none
of the quantities $\nu_v,\mu_v,m$.

For this extension, choose optimal tours using the aggregate location
penalties and a fixed tie-breaking rule based on locations, not on request
indices or arrival times. Thus reordering requests or deleting null entries
does not change $A_\lambda$. The sample timestamps are not used. The
actual decisions are made chronologically, but they use the same fixed
anchor set and do not depend on earlier decisions. Consequently, the cost
has the identity
\begin{equation}\label{eq:poisson-accounting}
 \ALG=\TSP(A_\Lambda(\bm{X}))
       +\sum_{i=1}^{M}h_\Lambda(Y_i,\bm{X}),
\end{equation}
where $h_\lambda$ is exactly the function in \eqref{eq:exact-h}.
Both this cost and the offline optimum are unchanged by reordering the
actual requests.

\begin{proposition}\label{prop:poisson-exact}
For independent location processes with deterministic integrable intensities,
the preceding algorithm is $(2+\sqrt2)$-competitive. It uses one independent
sample of the entire arrival process and one exact offline PC-TSP computation,
without knowing the intensities or the expected number of arrivals.
\end{proposition}
\begin{proof}
If $m=0$, both inputs are empty almost surely and all costs are zero.
Assume $m>0$. For the analysis only, enumerate the sampled events in an
independent uniformly random order. By the location-based tie-breaking
rule, this does not change the algorithm's anchors or cost. We continue
to denote the resulting sample vector by $\bm{X}$.
Conditional on $N=k$, its entries are independent with common distribution
\[
 D(v)=\frac{\mu_v}{m}\qquad(v\in V).
\]
Indeed, the independent Poisson location counts conditioned on their sum
have the multinomial distribution with these probabilities; a uniformly
random enumeration gives the stated independent sequence. This is the
finite-intensity representation of a Poisson process; see
\cite[Proposition~3.8]{LastPenrose}.
This assertion need not hold for chronologically ordered locations when
the intensities vary differently over time. We do not reorder the online
stream; instead, we use the order invariance of
\eqref{eq:poisson-accounting}.

Fix $\lambda\ge1$, and write $\bm{X}^{-i}$ for the sample with its $i$th
request deleted. Only one occurrence is deleted, even if other requests
have the same location. The unequal sample and actual counts prevent the
coordinatewise exchange from \Cref{sec:exact}. We use the following
identity instead:
\begin{equation}\label{eq:poisson}
 \E\!\left[\sum_{i=1}^{M}h_\lambda(Y_i,\bm{X})\right]
 =\E\!\left[\sum_{i=1}^{N}h_\lambda(X_i,\bm{X}^{-i})\right].
\end{equation}
To prove it, let $Z,Z_1,Z_2,\ldots$ be independent with law $D$,
independent of the sample, and set
\[
 a_k=\E[h_\lambda(Z,(Z_1,\ldots,Z_k))]\qquad(k\ge0),
\]
where the input is empty for $k=0$.
Conditional on $\bm{X}$, independence of the actual process gives
\[
 \begin{aligned}
  \E\!\left[\sum_{i=1}^{M}h_\lambda(Y_i,\bm{X})
             \,\middle|\,\bm{X}\right]
  &=\sum_{v\in V}\mu_v h_\lambda(v,\bm{X})\\
  &=m\E_Z[h_\lambda(Z,\bm{X})].
 \end{aligned}
\]
Here the first equality simply counts the actual arrivals at each location,
so it does not assert that the chronological $Y_i$ are independent given $M$.
Averaging gives $m\sum_{k\ge0}\Prb(N=k)a_k$.
On the other hand, conditional on $N=k\ge1$, each $X_i$ is independent of
the other $k-1$ sampled locations, all with law $D$. Therefore
\[
 \E\!\left[\sum_{i=1}^{N}h_\lambda(X_i,\bm{X}^{-i})
              \,\middle|\,N=k\right]=ka_{k-1}.
\]
Using $k\Prb(N=k)=m\Prb(N=k-1)$, we obtain
\[
 \begin{aligned}
  \E\!\left[\sum_{i=1}^{N}h_\lambda(X_i,\bm{X}^{-i})\right]
  &=\sum_{k\ge1}k\Prb(N=k)a_{k-1}\\
  &=m\sum_{k\ge0}\Prb(N=k)a_k.
 \end{aligned}
\]
This proves \eqref{eq:poisson}, the finite-count version of the Poisson
deletion identity; see also \cite[Theorem~4.1]{LastPenrose}.
All sums are justified by nonnegativity. They are finite because
$h_\lambda(v,\bm{x})\le2d(v,r)$ and $\E[N]=\E[M]=m<\infty$.

We next bound the right-hand side of \eqref{eq:poisson} using the original
sample optimum. Fix any realization $\bm{x}=(x_i)_{i\in[n]}$ and take
$\bm{y}=(\perp,\ldots,\perp)$ in \Cref{lem:containment}. Its replacement
vector $\bm{x}^{(i)}$ is obtained by replacing $x_i$ with $\perp$.
Since null entries are ignored and the chosen anchor set depends only on
aggregate location penalties,
\[
 A_\lambda(\bm{x}^{(i)})=A_\lambda(\bm{x}^{-i}),
 \qquad
 h_\lambda(x_i,\bm{x}^{(i)})=h_\lambda(x_i,\bm{x}^{-i}).
\]
Thus \Cref{lem:containment} directly gives
\begin{equation}\label{eq:poisson-deletion-bound}
 \sum_{i=1}^{n}h_\lambda(x_i,\bm{x}^{-i})
 \le\left(2+\frac2\lambda\right)\TSP(A_1(\bm{x}))
     +\sum_{i\in[n]:\,x_i\notin A_1(\bm{x})}w(x_i).
\end{equation}
For the empty sample, this bound holds with both sides zero.

Finally, let
\[
 C=\TSP(A_1(\bm{X})),\qquad
 P=\sum_{i\in[N]:\,X_i\notin A_1(\bm{X})}w(X_i),
\]
so $C+P=\OPT(\bm{X})$.
Since every sample is finite almost surely, \Cref{lem:exact-length} applies
conditional on that sample, including its realized length $N$. Hence
\[
 \E[\TSP(A_\Lambda(\bm{X}))]
 =\E[\OPT_b(\bm{X})]\le\E[C]+b\E[P].
\]
Applying \eqref{eq:poisson} for each fixed multiplier, followed by
\eqref{eq:poisson-deletion-bound}, and averaging over the independent
$\Lambda$ gives
\[
 \begin{aligned}
  \E\!\left[\sum_{i=1}^{M}h_\Lambda(Y_i,\bm{X})\right]
  &=\E\!\left[\sum_{i=1}^{N}h_\Lambda(X_i,\bm{X}^{-i})\right]\\
  &\le\left(2+\frac1b\right)\E[C]+\E[P].
 \end{aligned}
\]
The sample and actual inputs have the same distribution of request counts
at each location, and the offline optimum does not depend on their order.
Consequently, $\E[C+P]=\E[\OPT(\bm{Y})]$.
Combining the last two estimates with \eqref{eq:poisson-accounting} gives
\[
 \begin{aligned}
  \E[\ALG]
  &\le\left(3+\frac1b\right)\E[C]+(b+1)\E[P]\\
  &=(2+\sqrt2)\E[\OPT(\bm{Y})],
 \end{aligned}
\]
as required.\qed
\end{proof}

\end{document}